\documentclass[conference]{IEEEtran}

\usepackage[margin=0.85in]{geometry}
\usepackage{listings}
\usepackage{xcolor}

\lstdefinestyle{leanbase}{
  keywordstyle=\bfseries\color{blue!55!black},
  commentstyle=\itshape\color{blue!45!black},
  morekeywords={theorem,lemma,def,by,Finset,Type,Prop,fun},
  morecomment=[l]{--},
  columns=fullflexible,keepspaces=true,showstringspaces=false,
  frame=single,framerule=0.4pt,
  literate=
    {≠}{{$\neq$}}1 {≤}{{$\leq$}}1 {≥}{{$\geq$}}1 {⁻¹}{{$^{-1}$}}1
    {‖}{{$\Vert$}}1 {•}{{$\cdot$}}1 {⟪}{{$\langle\!\langle$}}2 {⟫}{{$\rangle\!\rangle$}}2
    {⟨}{{$\langle$}}1 {⟩}{{$\rangle$}}1 {∀}{{$\forall$}}1 {∃}{{$\exists$}}1
    {∈}{{$\in$}}1 {→}{{$\rightarrow$}}1 {∧}{{$\wedge$}}1 {↦}{{$\mapsto$}}1 {⇒}{{$\Rightarrow$}}1
    {γ}{{$\gamma$}}1 {ι}{{$\iota$}}1 {λ}{{$\lambda$}}1 {α}{{$\alpha$}}1
    {β}{{$\beta$}}1 {δ}{{$\delta$}}1 {ℝ}{{$\mathbb{R}$}}1
    {₁}{{$_1$}}1 {₂}{{$_2$}}1
}

\lstdefinestyle{leanone}{style=leanbase,
  basicstyle=\ttfamily\small,
  framesep=6pt,xleftmargin=6pt,xrightmargin=6pt,
  aboveskip=1em,belowskip=1em,
  breaklines=true,breakatwhitespace=true,
}

\lstdefinestyle{leantwo}{style=leanbase,
  basicstyle=\ttfamily\footnotesize,
  framesep=3pt,xleftmargin=2pt,xrightmargin=2pt,
  aboveskip=0.7em,belowskip=0.7em,
  breaklines=true,breakatwhitespace=true,
  breakindent=1em,
  postbreak=\mbox{\textcolor{blue!55!black}{$\hookrightarrow$}\space},
}

\usepackage{amsmath,amssymb,amsthm,amsfonts,mathtools}
\usepackage{graphicx}
\usepackage{tikz}
\usepackage{enumitem}
\usepackage{siunitx}
\usepackage{xcolor}
\usepackage{caption}
\usepackage{subcaption}
\usepackage{booktabs}
\usepackage{multirow}
\usepackage{makecell}
\usepackage{enumitem}
\usepackage{xspace}
\usepackage[hidelinks]{hyperref}

\usepackage[most]{tcolorbox}

\newtcolorbox{rectbox}[1][]{
  colback=white,
  colframe=black!70!black,
  colbacktitle=white!70!white,
  coltitle=black,
  fonttitle=\bfseries,
  title=#1,
  boxrule=1pt,
  arc=0pt,
  outer arc=0pt,
  left=2pt,
  right=2pt,
  top=2pt,
  bottom=2pt
}

\newcommand {\name}{\texttt{CONSENSUS}\xspace}

\begin{document}

\title{\name: Secure Cooperative Positioning for Autonomous Systems}

\author{
\IEEEauthorblockN{Arslan Mumtaz, Mridula Singh}
\IEEEauthorblockA{
\textit{CISPA Helmholtz Center for Information Security}
}
}

\maketitle

\begin{abstract}
Large fleets of autonomous devices require frequent and secure position updates. Existing secure-positioning approaches rely on dedicated bidirectional ranging between each UE and multiple trusted infrastructure anchors, causing infrastructure resource use to grow with the number of UEs and the update rate. Sidelink TWR between nearby UEs offers a lower-cost alternative because cooperating UEs are within direct communication range and can use shorter, lower-power links without additional infrastructure exchanges. One-way anchor broadcasts provide another scalable option because a single transmission can serve many UEs. However, neither measurement is sufficient for secure positioning on its own. Sidelink TWR measures distance between mobile UEs whose positions may be manipulated jointly, while one-way broadcast ranging can be manipulated to make the apparent distance either smaller or larger than the true distance.

We present \name, a cooperative secure-positioning framework that combines scalable sidelink and broadcast measurements with fewer authenticated anchor--UE TWRs and verifies UE positions jointly. We characterize when sidelink TWR can securely replace anchor--UE ranging and prove that when further sidelink-only replacement is impossible under joint UE manipulation. We overcome this limit using broadcast-assisted verification, reducing dedicated infrastructure ranging to one anchor--UE TWR per UE, and introduce region containment to support changing UE geometries. We prove the main position-integrity results geometrically and machine-check them in Lean~4. A robotic prototype using UWB hardware chips validates the schemes under mobility, ranging noise, link conditions, and controlled delay attacks, while 5G-LENA evaluation under realistic resource allocation, propagation, interference, retransmissions, and sidelink reuse shows reduced infrastructure ranging and improved scalability of secure position updates.

\end{abstract}

\section{Introduction}

Autonomous robots, vehicles, and drones are increasingly operating in large fleets across public and industrial environments. Starship has completed more than eight million autonomous deliveries, while Waymo exceeded one million fully autonomous rides per month~\cite{starship_robots,waymo}. They are already being incorporated as part of disaster response and police operations~\cite{amazon_primeair,wfp_drones,eff_dfr,amazon_robots}.  

These systems must know where they are to navigate, maintain separation, and coordinate their motion. Because these devices move continuously, their positions must be updated frequently~\cite{3gpp22261,3gpp38857}. The position used by the device must also remain correct when the wireless signals used for positioning are manipulated~\cite{gnss-wasp,yang2023location}. Positioning at fleet scale must therefore provide frequent updates to many moving devices while preventing an adversary from causing a device to accept a false position.

\smallskip
\subsubsection*{\textbf{The Problem}}
Existing secure-positioning schemes obtain distance measurements to trusted infrastructure anchors, such as base stations, at fixed and known positions~\cite{Sastry_Secure_Verification,Dave_Singlee_location_DB,capkun2006secure}. Secure ranging is commonly implemented using authenticated two-way ranging (TWR) designed to prevent an adversary from making a measured distance smaller than the true distance~\cite{vrange,UWB802.15.4z,Apple_HRP}. With secure TWR to sufficiently many appropriately placed anchors, a UE is geometrically constrained to its true position, such that any accepted false position requires at least one selected non-reducible distance to decrease~\cite{Dave_Singlee_location_DB,capkun2006secure}. A key challenge in secure positioning is scalability. 
\smallskip

\subsubsection*{\textbf{(i) Scalability}} Obtaining TWR measurements requires dedicated bidirectional communication between every UE and multiple anchors. These exchanges must be repeated whenever a new secure position is needed. As the number of UEs or the required update rate increases, more ranging exchanges must be scheduled within the same interval, increasing the time--frequency resources used for secure positioning. Scalable alternatives include sidelink TWR between nearby UEs and one-way broadcasts from infrastructure anchors.
Technologies such as 3GPP NR sidelink positioning~\cite{3gpp23586}, IEEE~802.11az~\cite{IEEE80211az2022}, and ultra-wideband (UWB)~\cite{UWB802.15.4z} support direct ranging between nearby devices. A sidelink TWR provides a distance measurement shared by two UEs without another anchor exchange, while a one-way anchor broadcast can provide positioning information to many UEs from a single infrastructure transmission~\cite{GNSS_book,GNSS_book_misra}. Both therefore present an opportunity to reduce the number of dedicated anchor--UE TWR exchanges required for frequent secure position updates.
\smallskip

\subsubsection*{\textbf{(ii) Security}} 
\begin{figure}[t]
    \centering
    \includegraphics[width=1\linewidth]{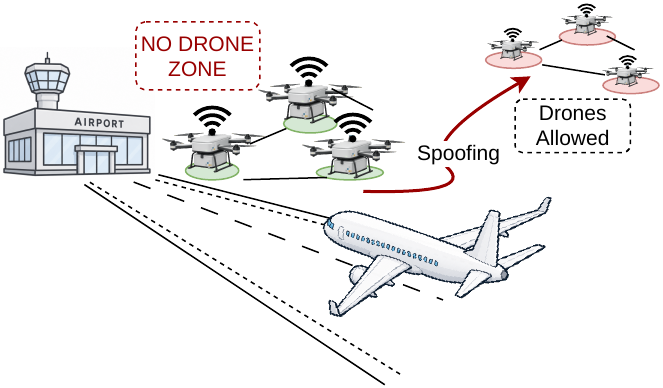}
    \caption{Example scenario where coordinated spoofing moves multiple drones from a restricted area to false positions while preserving their relative formation.}
    \label{fig:motivation}
\end{figure}

These scalable measurements do not provide the same security guarantees as authenticated anchor--UE TWR~\cite{Sastry_Secure_Verification,Dave_Singlee_location_DB,capkun2006secure}. Sidelink TWR preserves upper bounding guarantees of TWR, but both endpoints are mobile UEs whose positions may be manipulated together as shown in \autoref{fig:motivation}, while their mutual distance remains unchanged or increases~\cite{yang2023location,gnss-wasp}. We call this \emph{joint position manipulation}. In contrast, one-way anchor broadcasts provide information from known infrastructure, but the measured broadcast distance may be reduced or enlarged arbitrarily~\cite{motallebighomi2023location,panos_Gnss_relay,panos_time_transfer}. Secure positioning must therefore combine these measurements with the remaining TWR measurements and verify the resulting UE positions jointly.

\smallskip
\subsubsection*{\textbf{The Question}}
\textbf{\textit{We ask when dedicated anchor--UE TWR measurements can be replaced by scalable sidelink and one-way broadcast measurements while preserving position integrity.}} Answering this question requires determining how many infrastructure ranging measurements can be replaced before the remaining anchor and sidelink measurements become insufficient for position integrity.

\smallskip
\subsubsection*{\textbf{Our Approach}}
We present \name, a cooperative secure-positioning framework that combines a reduced set of authenticated anchor--UE TWR measurements with scalable sidelink TWR and one-way anchor broadcasts. Because these measurements are individually insufficient for secure positioning, \name introduces joint geometric verification checks that determine whether any false individual or joint UE configuration remains consistent with the complete measurement set. This lets us characterize both when dedicated infrastructure ranging can be safely replaced and when further replacement is impossible. To establish this security boundary, we analyze the smallest cooperative groups that expose each possibility and limitation, thereby isolating the role of each measurement and the minimum infrastructure information required for secure verification. These configurations are analytical building blocks rather than limits on system size; our evaluation applies the resulting mechanisms to large UE populations and studies scalability with fleet size, mobility, and position-update rate.
\smallskip

\subsubsection*{\textbf{Our Contributions}}
Our major contributions are:
\begin{itemize}\setlength{\itemsep}{6pt}
\item We introduce joint geometric verification that combines anchor--UE TWR, sidelink TWR, and infrastructure broadcasts to defend cooperating UEs against individual and joint position manipulation.

\item We characterize how many anchor--UE TWR links can be replaced by scalable measurements. We prove when sidelink substitution is secure, show where sidelink-only replacement fails, and use broadcast-assisted verification and region containment to reduce infrastructure ranging to one anchor--UE TWR per UE.

\item We prove the position-integrity guarantees geometrically and mechanize the main security results in Lean~4.

\item We build a UWB robotic prototype implementing anchor--UE TWR, sidelink TWR, and TWR--broadcast measurements, and evaluate verification availability, ranging noise, antenna-dependent link conditions, mobility, and controlled delay attacks.

\item We evaluate network-scale performance in 5G-LENA under NR resource allocation, propagation, interference, retransmissions, and sidelink reuse, quantifying infrastructure resource use, verification latency, supported mobility, and scalability.
\end{itemize}

\section{Background}
\label{sec:background}

Our constructions use three types of ranging information: anchor--UE TWR, sidelink TWR between nearby UEs, and one-way infrastructure broadcasts. These measurements differ in their communication cost and behavior under delay attacks. We summarize the properties needed for the cooperative constructions developed later.
\smallskip

\subsubsection{\textbf{One-Way Broadcast Positioning}}

Broadcast positioning allows one infrastructure transmission to serve many UEs without a separate uplink exchange. GNSS is a prominent example, where satellites transmit their position and transmission time and the UE estimates its position and clock offset from several received signals~\cite{GNSS_book,GNSS_book_misra}. This clock offset creates a security limitation. A common delay can be absorbed into the estimated clock offset, while differences among signal delays change the estimated position~\cite{motallebighomi2023location,panos_Gnss_relay,panos_time_transfer}. A delay-only attacker can therefore manipulate the estimated position even when the false position is closer to some broadcast anchors. Authentication prevents modification of the transmitted message but does not prevent manipulation of its arrival time. One-way broadcast alone therefore does not provide a non-reducible anchor distance.
\smallskip

\subsubsection{\textbf{Two-Way and Sidelink Ranging}}
In TWR, the UE exchanges ranging messages with an anchor and measures the round-trip propagation time using its local clock~\cite{Aanjhan_magazin,twr_ion,UWB-PR,5G_positioning}. A delay-only attacker can preserve or increase the resulting distance but cannot reduce it below the true distance~\cite{UWB-ED,Sastry_Secure_Verification,Dave_Singlee_location_DB,capkun2006secure}. Secure positioning uses several such measurements to fixed anchors so that a false position requiring any selected distance to decrease is rejected~\cite{Sastry_Secure_Verification,Dave_Singlee_location_DB,capkun2006secure}. The drawback is that every anchor--UE TWR requires a dedicated bidirectional exchange, so infrastructure resource use grows with the number of UEs and their verification rate.
\smallskip

Nearby UEs can perform authenticated TWR directly over sidelink~\cite{3gpp23586}, obtaining the same non-reducibility property for their pairwise distance~\cite{UWB-PR,vrange}. Sidelink is attractive because the links are short, geographically separated UE pairs can reuse wireless resources, and one measurement is shared by both participating UEs. However, both endpoints are mobile. Sidelink TWR constrains their relative separation but does not directly constrain either UE with respect to the fixed infrastructure. Several UEs may therefore be manipulated jointly while their pairwise distances remain unchanged or increase~\cite{gnss-wasp}.
\medskip

\subsubsection{\textbf{Joint Position Spoofing}} GNSS-WASP \cite{gnss-wasp} demonstrates this threat in practice by using synchronized spoofing transmitters to manipulate multiple moving GNSS receivers while approximately preserving their formation and relative distances~\cite{gnss-wasp}. Such an attack can evade checks that rely only on agreement among neighboring receivers. Cooperative positioning must therefore secure the joint configuration of the cooperating UEs rather than verify each UE or each sidelink distance independently.
\medskip

\subsubsection{\textbf{Combining TWR with Broadcast}}
Prior work shows that one-way broadcast can provide additional anchor-referenced information when combined with TWR~\cite{mumtaz2025trick}. A UE performs TWR with one infrastructure anchor and receives a synchronized broadcast from another anchor. Combining the corresponding timing information cancels the UE clock offset and gives the sum of the UE's distances to the two anchors. This TWR--broadcast sum can remain unchanged or increase under delay attacks but cannot become smaller than its true value. This property applies to the combined measurement, not to the broadcast alone. 
\medskip

\subsubsection{\textbf{Cooperative Secure Positioning}}
The open question is how anchor--UE TWR, sidelink TWR, and TWR--broadcast measurements can be combined to provide secure and scalable cooperative positioning. In particular, it is unclear when anchor--UE TWR can be replaced by sidelink TWR, how much fixed-infrastructure information must remain under joint UE manipulation, and when TWR--broadcast measurements can provide the missing anchor reference. These questions determine how far infrastructure ranging can be reduced without losing position integrity.
\section{System and Threat Model}
\label{sec:sysmodel}
\subsection{\textbf{System Model}}

We consider a positioning system in which mobile user equipments (UEs) obtain measurements from infrastructure anchors and nearby UEs. Our objective is to verify the UE positions while reducing the number of dedicated two-way ranging exchanges required between each UE and the infrastructure. We consider three roles in the system. The first is the \emph{TWR anchor}, which exchanges authenticated ranging signals with a UE to obtain a two-way distance measurement. The second is the \emph{broadcast anchor}, which transmits one-way positioning signals that can be received by multiple UEs without a separate uplink response from each UE. The third is the UE, which obtains measurements from the infrastructure and may also perform authenticated TWR directly with nearby UEs over sidelink. The TWR-anchor and broadcast-anchor roles may be provided by different infrastructure nodes or by the same node. For example, a terrestrial base station may support both roles, whereas a GNSS satellite may provide only one-way broadcast measurements. The system may contain an arbitrary number of anchors and UEs. To characterize the security properties of cooperative verification, we begin with the smallest anchor and UE configurations needed for each construction. These configurations are analytical building blocks rather than limits on the size of the system.

\subsection{\textbf{Threat Model}}

\subsubsection{\textbf{Adversary Objective}}

We consider an adversary that aims to make one or more honest UEs accept false positions. The adversary may target a single UE or manipulate several cooperating UEs jointly. A successful attack changes the accepted position of at least one honest UE while satisfying the measurements and geometric checks used for verification.

\medskip
\subsubsection{\textbf{Adversary Capabilities}}

The adversary may use one or multiple colluding radios and control the wireless channel on anchor--UE and sidelink links. It can intercept, suppress, replay, relay, inject, and delay signals, and may apply different delays to different links. It may also coordinate these manipulations across several UEs~\cite{gnss-wasp}.

Defenses against time-of-arrival advancement and distance-reduction attacks have been widely studied and standardized~\cite{IEEE80211az2022,Apple_HRP,UWB802.15.4z,vrange,leo-range}. Our threat model builds on this secure-ranging property. We use a provably secure UWB ranging design against distance reduction in the prototype, based on the secure PHY mechanisms of IEEE~802.15.4z~\cite{IEEE802154z2020,Apple_HRP}. The attacker may attempt early-detection, relay, or signal-manipulation attacks, but successful distance reduction remains prevented or bounded by the underlying ranging design. The ranging messages are authenticated and covered by integrity checks, so the adversary cannot forge valid protocol contents or alter authenticated timestamps and identities. It may nevertheless delay or relay valid signals. Consequently, anchor--UE TWR and sidelink TWR can remain unchanged or increase, but cannot be reduced below the true distance. The same non-reducibility property applies to the combined TWR--broadcast sum-of-distances measurement, whereas one-way broadcast measurements alone do not provide this property~\cite{mumtaz2025trick}.

\medskip
\subsubsection{\textbf{Trust Assumptions}}

Infrastructure anchors are trusted to report their positions and execute ranging correctly. Cooperating UEs are assumed to be authenticated, follow the protocol, and report measurements correctly, allowing us to isolate the security provided by the wireless measurements and their joint geometry. Compromised UEs may violate these assumptions by reporting false information or deviating from the protocol; we consider this stronger adversary separately in \autoref{sec:malicious-ue}.

\medskip
\subsubsection{\textbf{Security Goal}}

Our goal is to ensure position integrity for honest UEs. We consider a cooperative configuration secure if an adversary cannot make an honest UE accept a false position while satisfying all required measurements and geometric checks. To establish this, we show that any false configuration passing the geometric checks must reduce at least one selected non-reducible measurement, which a delay/relay attacker cannot do.
\section{Cooperative Verification}
\label{sec:coop-geometric-nonreducibility}

\subsection{\textbf{Overview}} \name provides scalable secure positioning by reducing the number of dedicated anchor--UE TWR exchanges and using sidelink TWR and one-way anchor broadcasts for part of the positioning information. 

\begin{figure} \centering \includegraphics[width=0.9\linewidth]{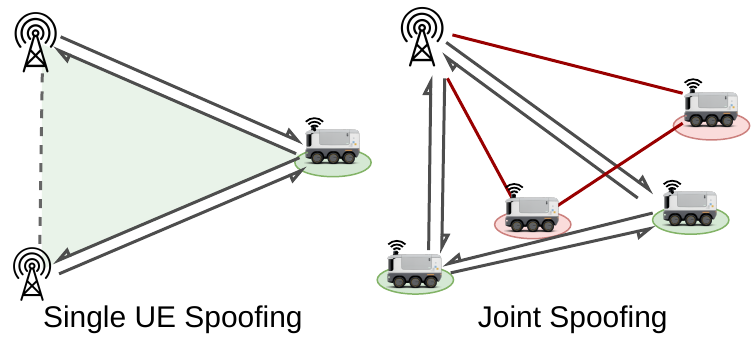} \caption{Single-UE spoofing is constrained by fixed anchors, while joint spoofing can move multiple UEs together while preserving their relative distances.} \label{fig:joint spoofing} \end{figure} 

\smallskip
\subsubsection*{\textbf{Scalable Measurements}}
Sidelink TWR provides shared distance measurements without additional infrastructure exchanges, while one anchor broadcast can serve many UEs. However, neither has the same security property as anchor--UE TWR. Sidelink TWR remains non-reducible, but because both endpoints are mobile as shown in \autoref{fig:joint spoofing}, several UEs may be manipulated jointly while their relative distances remain unchanged or increase. One-way broadcast is tied to fixed infrastructure but can be manipulated for reduction as well as enlargement attacks. We therefore combine these scalable measurements with fewer anchor--UE TWRs and joint geometric checks to rule out false individual and group configurations.
\smallskip 

\subsubsection*{\textbf{Security of Sidelink Replacement}} We study the smallest cooperative configurations that reveal when sidelink TWR can replace anchor--UE TWR. With two UEs, one shared sidelink can replace one anchor--UE TWR per UE under suitable geometry while preserving position integrity. We then consider three UEs, each with one anchor--UE TWR and two sidelinks, and show that this further replacement is not secure in general. These minimal cases identify the secure substitution and its limit rather than restricting the size of the cooperating system. We apply the resulting constructions to much larger UE populations and evaluate how they scale with fleet size, mobility, update rate, and infrastructure resource use.

\smallskip 
\subsubsection*{\textbf{Broadcast-Assisted Verification}}
The impossibility result shows that further sidelink replacement requires additional information from fixed infrastructure. Instead of adding another anchor--UE TWR per UE, we use one-way anchor broadcasts that can serve many UEs at once. Although a broadcast measurement alone can be decreased or enlarged by an attacker, combining it with one anchor--UE TWR provides a non-reducible TWR--broadcast constraint. Together with sidelink TWR and joint geometric checks, this reduces the requirement to one anchor--UE TWR per UE while preserving position integrity.
\begin{figure}[t]
    \centering
    \includegraphics[width=0.6\linewidth]{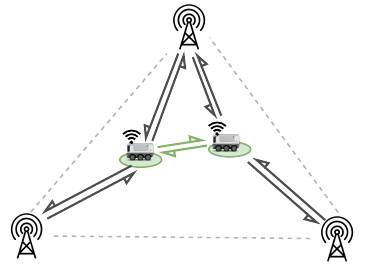}
    \caption{Scheme~I uses two anchor--UE TWRs per UE and one sidelink; each UE must lie inside the triangle formed by its two anchors and the other UE.}
    \label{fig:duet}
\end{figure}
\smallskip
\subsubsection*{\textbf{Verification under Mobility}} The above construction still depends on the cooperating UEs satisfying the required geometry. As the UEs move, that geometry may no longer be available even though valid TWR, sidelink, and broadcast measurements can still be obtained. We therefore generalize the verification process through position verification by region containment. Instead of requiring a particular UE arrangement, the method determines the set of positions consistent with the available measurements and introduces additional measurements only when more than one position remains possible.
\smallskip

\subsection{\textbf{Two UEs with One Sidelink (TWR Only)}}
\label{ssec:one-sidelink}

We first determine how much anchor--UE TWR can be replaced by sidelink TWR alone. In 2D, independently verifying two UEs requires six anchor--UE TWRs (without cooperation using multilateration), three per UE. Scheme~I replaces one TWR from each UE with a single shared sidelink, reducing the requirement to four anchor--UE TWRs and one sidelink TWR. Let \(\mathcal T=\triangle(\mathbf a_1,\mathbf a_2,\mathbf a_3)\) denote the triangle formed by three trusted anchors. The UEs share one TWR anchor and each use one distinct anchor, providing a common infrastructure reference and constraints from different directions. Scheme~I specifies this assignment and the geometric checks required for secure substitution.

\begin{rectbox}[\centering Scheme I: 2 UEs with 1 Sidelink (TWR Only)]

\underline{TWR Measurements:}

\begin{itemize}
    \item UE~1 performs authenticated TWR with
    \(\mathbf a_1\) and \(\mathbf a_3\).

    \item UE~2 performs authenticated TWR with
    \(\mathbf a_2\) and \(\mathbf a_3\).

    \item UE~1 and UE~2 perform one authenticated sidelink TWR with each other.
\end{itemize}

\underline{Geometric Checks:}

\begin{itemize}
    \item Both measured positions must lie inside the infrastructure triangle
    \[
    \widehat{\mathbf p}_1,\widehat{\mathbf p}_2
    \in\operatorname{int}\mathcal T.
    \]

    \item Each measured UE position must lie inside the triangle formed by its two TWR anchors and the measured position of the other UE
    \[
    \widehat{\mathbf p}_1
    \in
    \operatorname{int}
    \triangle(\mathbf a_1,\widehat{\mathbf p}_2,\mathbf a_3),
    \qquad
    \widehat{\mathbf p}_2
    \in
    \operatorname{int}
    \triangle(\mathbf a_2,\widehat{\mathbf p}_1,\mathbf a_3).
    \]
\end{itemize}

The configuration is accepted only when both geometric checks hold.

\end{rectbox}

The first check keeps both measured positions inside the infrastructure region. The second checks whether the sidelink can replace the removed anchor measurements by relating each UE to its two TWR anchors and the measured position of the other UE. Both checks use only trusted anchor positions and measured UE positions, without requiring the true positions (as it remains unknown during verification).

\smallskip
\subsubsection*{\textbf{Security Intuition}}
Since TWR provides an upper bound on the measured distance, an adversary cannot decrease it below its true value. Security therefore requires that any false configuration satisfying the geometric checks reduce at least one of the four anchor--UE distances or the shared sidelink distance. 

\smallskip
\subsubsection{\textbf{Single-UE Spoofing}}
Suppose only UE~1 is moved. Its measured position must remain inside the triangle formed by \(\mathbf a_1\), \(\mathbf a_3\), and UE~2. Any different position inside this triangle must be closer to at least one of these three points. Thus, either an anchor--UE distance or the sidelink distance must decrease. The same argument applies to UE~2.

\smallskip
\subsubsection{\textbf{Joint Spoofing}}
When both UEs are moved, their sidelink distance may remain unchanged while the pair moves relative to the infrastructure. The reciprocal containment checks prevent this. If all four anchor--UE distances remain unchanged or increase, the UE--UE distance must decrease. Conversely, if the sidelink distance remains unchanged or increases, at least one anchor--UE distance must decrease. Hence, no false joint configuration can preserve or increase all five selected distances.

\smallskip
\subsubsection{\textbf{Security Guarantee}}
Let \(\mathbf p_i\) and \(\widehat{\mathbf p}_i\) denote the true and measured positions of UE~\(i\). Under Scheme~I, all five selected TWR distances can remain unchanged or increase only if \((\widehat{\mathbf p}_1,\widehat{\mathbf p}_2)
=
(\mathbf p_1,\mathbf p_2)\). Thus, any false accepted configuration must reduce at least one anchor--UE or sidelink TWR distance. One shared sidelink can therefore replace one anchor--UE TWR per UE while preserving position integrity.

\smallskip
\subsubsection{\textbf{Necessity}}
\begin{figure}[t]
    \centering
    \includegraphics[width=0.65\linewidth]{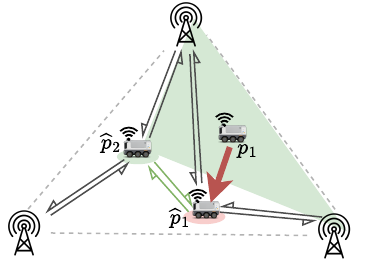}
    \caption{Without the containment check, a false position may satisfy all selected TWR measurements.}
    \label{fig:containment check}
\end{figure}

The use of one common TWR anchor and one distinct TWR anchor per UE is necessary because the sidelink does not add another fixed infrastructure reference. If both UEs use the same two anchors, they can move jointly away from them while preserving their mutual distance, increasing the anchor--UE distances without reducing the sidelink distance. The reciprocal containment checks are also required. Without either check, a UE may move to a false position without reducing any selected TWR distance, as illustrated in \autoref{fig:containment check}. Scheme~I therefore requires one common anchor, one distinct anchor per UE, and both containment checks.

\smallskip
\subsubsection{\textbf{Extension to 3-D}}
The construction extends directly to 3D. Four trusted anchors form the infrastructure tetrahedron \(\mathcal T=\operatorname{Tet}(\mathbf a_1,\mathbf a_2,\mathbf a_3,\mathbf a_4)\). UE~1 performs TWR with \(\mathbf a_1,\mathbf a_3,\mathbf a_4\), UE~2 with \(\mathbf a_2,\mathbf a_3,\mathbf a_4\), and the pair shares one sidelink TWR. The checks require \(\widehat{\mathbf p}_1\in\operatorname{int}\operatorname{Tet}(\mathbf a_1,\widehat{\mathbf p}_2,\mathbf a_3,\mathbf a_4)\) and \(\widehat{\mathbf p}_2\in\operatorname{int}\operatorname{Tet}(\mathbf a_2,\widehat{\mathbf p}_1,\mathbf a_3,\mathbf a_4)\). Thus, each UE uses three anchor--UE TWRs instead of four, with one shared sidelink replacing one anchor--UE TWR per UE.
\smallskip
\subsubsection{\textbf{Machine-Checked Proof}}
We formalize Scheme~I and its security conditions in Lean~4. The formal proof checks the four anchor--UE TWR constraints, the shared sidelink TWR constraint, and the two containment conditions together. It verifies that preserving or increasing all five TWR distances forces the measured UE positions to equal their true positions or violate a constraint. The complete Lean~4 development is provided in Appendix \ref{app:scon-proof}.

\subsection{\textbf{Limit of Sidelink-Only Substitution}}
\label{ssec:sidelink-limit}

The previous construction shows that one sidelink can replace one anchor--UE TWR per UE, but each UE still requires two infrastructure TWRs. We next ask whether additional sidelinks can reduce this further. We consider three UEs inside \(\mathcal T=\triangle(\mathbf a_1,\mathbf a_2,\mathbf a_3)\). Each UE performs TWR with one distinct anchor and sidelink TWR with the other two UEs, together with geometric checks analogous to the previous construction.

\begin{rectbox}[\centering Impossibility Result: 3 UEs with 2 Sidelinks per UE (TWR Only)]

\underline{TWR Measurements:}

\begin{itemize}
    \item UE~1, UE~2, and UE~3 perform authenticated TWR with
    \(\mathbf a_1\), \(\mathbf a_2\), and \(\mathbf a_3\), respectively.

    \item Each pair of UEs performs authenticated sidelink TWR.
\end{itemize}

\underline{Geometric Checks:}

\begin{itemize}
    \item All three measured UE positions must lie inside the infrastructure
    triangle \(\mathcal T\).

    \item The measured UEs must form a non-degenerate triangle, and each
    measured UE must lie inside the triangle formed by its assigned TWR
    anchor and the measured positions of the other two UEs
    \[
    \begin{aligned}
    \widehat{\mathbf p}_1 &\in
    \operatorname{int}\triangle
    (\mathbf a_1,\widehat{\mathbf p}_2,\widehat{\mathbf p}_3),\\
    \widehat{\mathbf p}_2 &\in
    \operatorname{int}\triangle
    (\mathbf a_2,\widehat{\mathbf p}_3,\widehat{\mathbf p}_1),\\
    \widehat{\mathbf p}_3 &\in
    \operatorname{int}\triangle
    (\mathbf a_3,\widehat{\mathbf p}_1,\widehat{\mathbf p}_2).
    \end{aligned}
    \]
\end{itemize}

\end{rectbox}

This configuration gives sidelink cooperation a strong test. Every pair of UEs performs secure TWR, every UE retains one secure TWR measurement to fixed infrastructure, and the measured positions must satisfy the cooperative geometry above. Nevertheless, these conditions are not sufficient to guarantee the three UE positions.

\smallskip
\subsubsection{\textbf{Security Problem}}

The two additional measurements of each UE are sidelinks to mobile UEs. They constrain the group geometry but do not add new fixed reference (or anchor point), so the UE group can still move jointly with respect to the anchors. An attacker can exploit this by slightly rotating and enlarging the UE triangle while keeping it inside \(\mathcal T\) and preserving the geometric checks. The sidelink distances increase, and each UE can move farther from its assigned anchor. Thus, all selected TWR distances remain unchanged or increase even though the accepted configuration is false.
\begin{figure}[t]
    \centering
    \includegraphics[width=0.65\linewidth]{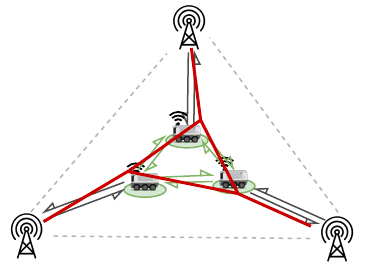}
    \caption{\textbf{Impossibility}: With one anchor TWR per UE, a false configuration can remain inside \(\mathcal T\) while preserving or increasing all selected TWR distances.}
    \label{fig:ring-failure}
\end{figure}
\smallskip
\subsubsection{\textbf{Concrete Counterexample}}

We prove the impossibility result with an explicit three-UE construction. The anchors form an equilateral triangle, and the true UE positions form a smaller triangle inside it. A small common rotation and outward scaling produces false UE positions that remain inside the infrastructure triangle and satisfy the geometric checks. The scaling increases all sidelink distances, while the rotation and scaling move each UE farther from its assigned anchor. Hence, all six selected TWR distances increase even though the UE configuration is false. Since TWR prevents distance reduction but permits enlargement, the attack remains consistent with all measurements. Appendix \ref{app:sidelink-impossibility} gives the full construction, geometric proof, distance analysis, and numerical example.

\subsection{\textbf{Three UEs with Two Sidelinks (TWR + BRD)}}
\label{ssec:broadcast-assisted}

The previous result shows that sidelinks alone cannot reduce infrastructure ranging to one anchor--UE TWR per UE because they provide no additional fixed reference. We instead use one-way anchor broadcasts, which can serve many UEs with a single transmission. Although a broadcast measurement alone may be decreased or enlarged, combining TWR with one anchor and a synchronized broadcast from another gives the non-reducible sum
\[
\beta(\mathbf p;\mathbf a_i,\mathbf a_j)
=
\|\mathbf p-\mathbf a_i\|
+
\|\mathbf p-\mathbf a_j\|,
\qquad
\widehat{\beta}_{ij}\geq\beta(\mathbf p;\mathbf a_i,\mathbf a_j).
\]
For fixed \(\beta\), the feasible positions form an ellipse with foci \(\mathbf a_i\) and \(\mathbf a_j\). Thus, one anchor--UE TWR can be combined with broadcasts from other anchors to add fixed-infrastructure constraints without another bidirectional exchange.

\begin{rectbox}[\centering Scheme II: 3 UEs with 2 Sidelinks (TWR + BRD)]

\underline{Measurements:}

\begin{itemize}
    \item UE~1, UE~2, and UE~3 perform authenticated TWR with
    \(\mathbf a_1\), \(\mathbf a_2\), and \(\mathbf a_3\), respectively.

    \item Each UE receives authenticated broadcasts from the other two anchors.

    \item Each pair of UEs performs authenticated sidelink TWR.
\end{itemize}

\underline{Geometric Checks:}

\begin{itemize}
    \item All measured UE positions lie inside the infrastructure triangle
    \(\mathcal T\).

    \item Each measured UE position lies inside the triangle formed by its
    assigned TWR anchor and the other two measured UE positions:
    \[
    \begin{aligned}
    \widehat{\mathbf p}_1 &\in
    \operatorname{int}\triangle
    (\mathbf a_1,\widehat{\mathbf p}_2,\widehat{\mathbf p}_3),\\
    \widehat{\mathbf p}_2 &\in
    \operatorname{int}\triangle
    (\mathbf a_2,\widehat{\mathbf p}_3,\widehat{\mathbf p}_1),\\
    \widehat{\mathbf p}_3 &\in
    \operatorname{int}\triangle
    (\mathbf a_3,\widehat{\mathbf p}_1,\widehat{\mathbf p}_2).
    \end{aligned}
    \]

    \item The measured UE triangle is non-degenerate.
\end{itemize}

The configuration is accepted only when all required measurements and geometric checks hold.

\end{rectbox}

\smallskip
\subsubsection{\textbf{Security Intuition}}

If only one UE is manipulated, its containment triangle ensures that moving it to another accepted position must reduce its distance to its assigned anchor or to one of the other two UEs. Hence, at least one anchor--UE or sidelink TWR must decrease.
\begin{figure}[t]
    \centering
    \includegraphics[width=0.55\linewidth]{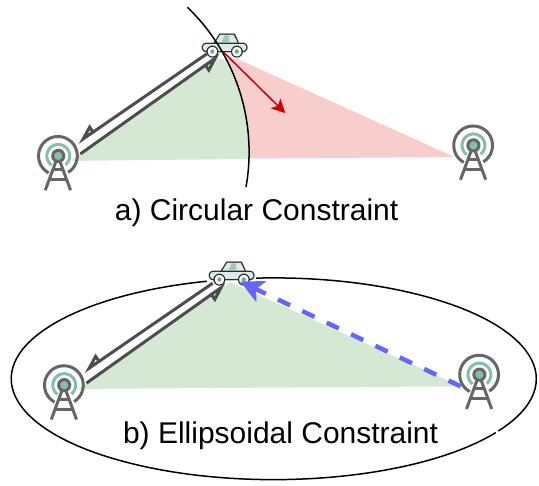}
    \caption{\textbf{(a)} With only TWR to \(\mathbf a_i\), an adversary can move the UE within the feasible region without reducing the TWR distance. \textbf{(b)} A broadcast from another anchor adds a TWR--broadcast sum-of-distances constraint, further restricting the UE with respect to fixed infrastructure.}
    \label{fig:broadcast-constraint}
\end{figure}
For joint manipulation, the additional TWR--broadcast constraints tie each UE to other fixed anchors. The three UEs can therefore no longer move together as in the sidelink-only attack while preserving or increasing every selected measurement. Under the geometric checks, any nonzero joint displacement must reduce at least one anchor--UE TWR, sidelink TWR, or TWR--broadcast sum.

\smallskip
\subsubsection{\textbf{Security Result}}

Any false configuration satisfying the geometric checks must reduce at least one selected non-reducible measurement. Since the delay-only attacker cannot do so, Scheme~II preserves position integrity with one anchor--UE TWR per UE.

\smallskip
\subsubsection{\textbf{Extension to Three Dimensions}}

The construction extends to 3D using four cooperating UEs and four infrastructure anchors. Each UE performs one anchor--UE TWR, receives broadcasts from the other three anchors, and performs sidelink TWR with the other three UEs. The 2D containment check becomes tetrahedral containment, together with additional geometric checks that ensure the measurements constrain all joint UE motion. Under these conditions, the construction preserves position integrity with one anchor--UE TWR per UE. Appendix~\ref{appendix:brd} gives the complete 3D conditions and proof.

\smallskip
\subsubsection{\textbf{Machine-Checked Proof}}

We formalize the measurement constraints and geometric checks of Scheme~II in Lean~4 and prove that any accepted false configuration must reduce at least one selected measurement. The complete development is provided in Appendix \ref{appendix:brd}.

\smallskip
\subsubsection{\textbf{Limitation under Mobility}}

Scheme~II requires cooperating UEs that satisfy the containment geometry. Mobility may make such a group unavailable even when valid measurements can still be obtained. This motivates the region-containment method presented next, which adapts verification to the available UE geometry.
\subsection{\textbf{Position Verification by Region Containment}}
\label{ssec:region-containment}

The previous constructions reduce anchor--UE TWR but require the cooperating UEs to satisfy a specific geometric arrangement. As UEs move, such an arrangement may not always be available. We therefore generalize verification by maintaining the region in which each UE can lie given its available anchor--UE TWR, TWR--broadcast, and sidelink measurements. Verification succeeds when this region becomes sufficiently small.
\begin{figure}[t]
    \centering
    \includegraphics[width=\linewidth]{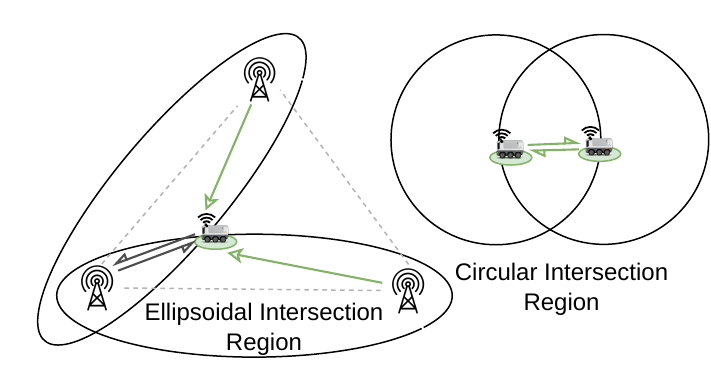}
    \caption{Position verification by region containment. Anchor--UE TWR and TWR--broadcast measurements first restrict each UE relative to the infrastructure. Sidelink TWR then removes positions that are inconsistent with neighboring UEs.}
    \label{fig:region-containment}
\end{figure}
\begin{rectbox}[\centering Scheme III: Position Verification by Region Containment]

\underline{Measurements:}
\begin{itemize}
    \item Each UE performs TWR with one infrastructure anchor.
    \item Each UE receives broadcasts from additional infrastructure anchors.
    \item Cooperating UEs perform sidelink TWR with one another.
\end{itemize}

\underline{Verification:}
\begin{itemize}
    \item Anchor--UE TWR and TWR--broadcast measurements first restrict each UE relative to the infrastructure.
    \item Sidelink TWR removes positions that cannot be consistent with the possible positions of neighboring UEs.
    \item The UE is verified when the remaining region is sufficiently small.
    \item If the region remains too large, additional measurements are obtained and the region is recomputed.
\end{itemize}

\end{rectbox}

\smallskip

\subsubsection{\textbf{Region Construction}}

For each UE, its anchor--UE TWR defines a circular region in 2D, while each TWR--broadcast measurement adds an ellipsoidal region determined by the corresponding infrastructure anchors. Their intersection gives the positions that remain possible from infrastructure measurements alone. Sidelink TWR then uses the possible positions of neighboring UEs to further reduce this region. A candidate position is removed if no possible position of the cooperating UE can satisfy their measured sidelink distance. With several cooperating UEs, this check is applied jointly across the available sidelink measurements. \autoref{fig:region-containment} illustrates this process.

\smallskip

\subsubsection{\textbf{Security and Verification}}

The security argument follows from the non-reducibility of the measurements used to construct the regions. Under a delay attack, anchor--UE TWR, sidelink TWR, and the TWR--broadcast sum can remain unchanged or increase, but cannot be reduced below their true values. The true joint UE configuration therefore remains feasible even when an attacker enlarges these measurements. In the noiseless model, if the measurements leave only one possible position for every UE, that position must be the true one. We provide the formal proof in Appendix~\ref{app:region-containment}.

\smallskip

\subsubsection{\textbf{Practical Verification}}

Real ranging error prevents the region from collapsing exactly to one point. We therefore calibrate the region size observed under benign measurements and verify a UE when its remaining uncertainty is below a threshold \(\tau\). If the region remains larger than this threshold, the system obtains another sidelink or anchor-referenced measurement and recomputes the region. This allows verification to adapt to the current UE geometry rather than requiring the fixed arrangements used by the previous constructions. The same procedure applies in 3D, where the regions become spherical and ellipsoidal regions. We formalize the noiseless region-containment guarantee in Lean~4, while the practical threshold is evaluated using the real ranging measurements in \autoref{sec:eval}.
% \begin{figure}
%     \centering
%     \includegraphics[width=0.55\linewidth]{Figures/Consensus-Page-48.pdf}
%     \caption{Caption}
%     \label{fig:placeholder}
% \end{figure}

\subsection{\textbf{Malicious UEs and Trust Boundaries}}
\label{sec:malicious-ue}

Our analysis assumes that cooperating UEs follow the protocol and report measurements correctly. We now consider a malicious UE that may manipulate radio signals, report false information, or tamper with its ranging hardware.
\smallskip

\subsubsection{\textbf{Antenna and Signal Manipulation}}
A malicious UE may use directional antennas, relays, or selective delays on different links. These attacks remain within our delay model because they can preserve or increase TWR and TWR--broadcast measurements, but cannot reduce them. The geometric checks therefore remain valid. Reducing a measurement by modifying the calibrated path between the antenna and ranging module instead requires physical modification of the device, which we treat as hardware compromise.
\smallskip

\subsubsection{\textbf{False Position and Measurement Reporting}}
Reporting a false position alone is insufficient because it must also satisfy the measurements used for verification. Anchor--UE TWR and the timing needed for TWR--broadcast constraints can be obtained by the trusted infrastructure, avoiding reliance on measurements reported by the UE. This requires coordination among anchors but no additional UE--anchor ranging exchanges. Sidelink TWR requires more care because one endpoint may be malicious and is used only when that UE cannot arbitrarily change the ranging result.
\smallskip

\subsubsection{\textbf{Ranging-Module Compromise}}
A compromised ranging module may alter timestamps or fabricate a distance smaller than the true distance, breaking the non-reduction property required by our proofs. We therefore require ranging and its cryptographic keys to remain within a tamper-resistant or tamper-responsive hardware boundary. Measurements from a compromised module cannot provide the same position-integrity guarantee. Thus, the security boundary is the integrity of the ranging measurement. False positions and added wireless delay do not break the guarantee, whereas directly reducing or fabricating a selected measurement violates the assumptions of our proofs.            % streamlined restructure (was: sec-cooperative)
\section{Evaluation}
\label{sec:eval}

\subsection{\textbf{Research Questions}}
We evaluate the proposed schemes using the following research questions.

\subsubsection{\textbf{RQ1 -- Verification Availability}}
How often can each scheme verify a UE under realistic UE and infrastructure geometries? Verification depends on whether suitable cooperating UEs are available within sidelink range and satisfy the required geometry. We therefore measure the fraction of verifiable UEs as UE density, sidelink range, deployment dimension, and infrastructure geometry vary.

\subsubsection{\textbf{RQ2 -- System-Level Scalability}}
Does cooperation reduce dedicated infrastructure ranging without shifting the same cost to sidelink communication? Cooperation reduces anchor--UE TWR but introduces sidelink TWR and, in some cases, fallback anchor ranging. We therefore measure anchor-ranging load, sidelink TWR, fallback ranging, and successful time--frequency reuse as the UE population grows.

\subsubsection{\textbf{RQ3 -- Verification Latency and Mobility}}
Does reducing communication resource use shorten the verification cycle and support higher UE mobility? Faster-moving UEs require more frequent verified position updates to remain within a given position-error bound. We therefore measure verification latency under realistic channel conditions and determine the maximum UE speed supported by the resulting update rate.

\subsubsection{\textbf{RQ4 -- Verification under Measurement Noise}}
Can region containment remain reliable under real ranging error and attacker-induced delay? In practice, benign measurement error produces a nonzero containment region, so verification uses a threshold calibrated from benign measurements. We therefore measure containment-region size under normal operation and controlled delay manipulation.

\subsubsection{\textbf{RQ5 -- Cascading Cooperation}}
Can verified UEs serve as local references to extend secure positioning beyond the initially verified group? We evaluate how cascading verification changes infrastructure and sidelink load, how many additional UEs can be supported, and when sidelink capacity becomes the limiting resource.
\subsection{\textbf{Methodology}}

We use three complementary evaluation settings. The UWB robotic testbed supports RQ1 and RQ4 by evaluating verification under controlled geometry, mobility, measurement noise, and delay manipulation. OpenCellID and geometric simulations extend the RQ1 analysis to larger deployment geometries, while 5G-LENA evaluates the network-scale resource use, latency, mobility, and cascading cooperation studied in RQ2, RQ3, and RQ5.

\begin{figure}[t]
    \centering
    \includegraphics[width=0.95\linewidth]{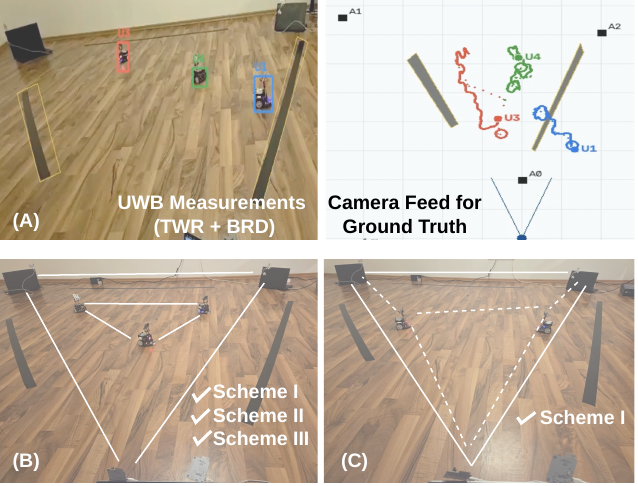}
    \caption{UWB robotic testbed used to evaluate verification availability under controlled and mobile geometries and verification under measurement noise and delay manipulation.}
    \label{fig:movingRobots}
\end{figure}

\subsubsection{\textbf{UWB Robotic Testbed}}

As shown in \autoref{fig:movingRobots}, we build a four-robot testbed using miniature sensor-equipped robots that follow programmed paths, each carrying a Qorvo \texttt{DWM3001CDK} UWB radio~\cite{QorvoDWM3001CDK}. Additional UWB nodes act as fixed infrastructure anchors. The radios provide hardware timestamps used to implement anchor--UE TWR, sidelink TWR, and the timing measurements required for TWR--broadcast constraints. For RQ1, the testbed lets us control anchor and UE geometry and compare fixed configurations with programmed mobility. For RQ4, it provides real ranging measurements for characterizing benign error, calibrating the verification threshold, and introducing controlled positive delays.
Measurements are collected in repeated cycles consisting of anchor synchronization, TWR exchanges, and scheduled broadcasts. A designated anchor provides the common timing reference, after which TWR and broadcast transmissions occur at fixed offsets to avoid interference. The synchronization among infrastructure anchors is part of the trusted infrastructure timing used to form the TWR--broadcast constraints \cite{mumtaz2025trick}. The resulting timestamps are used for position estimation and verification.
\subsubsection{\textbf{Infrastructure Geometry Dataset}}

\begin{figure}[t]
    \centering
    \includegraphics[width=1\linewidth]{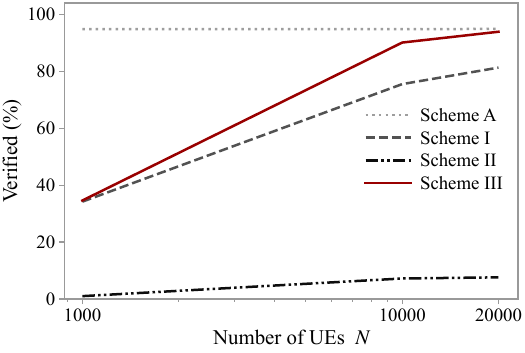}
    \caption{Verification availability with realistic infrastructure and road-constrained UE locations. Scheme~III approaches the infrastructure-only baseline as UE density increases, while Scheme~II remains limited by stricter geometry.}
    \label{fig:realdata}
\end{figure}
For RQ1, we study larger deployment geometries using LTE and 5G base-station locations and coverage information from OpenCellID in central Paris, with UEs placed along the corresponding OpenStreetMap road network~\cite{opencellid}. We additionally use controlled 2D and 3D simulations in which UE density, sidelink range, and dimension are varied independently to explain the trends observed under the realistic deployment coordinates.

\subsubsection{\textbf{5G-LENA System-Level Simulation}}

For RQ2, RQ3, and RQ5, we use 5G-LENA~\cite{PATRICIELLO2019101933}, an ns-3-based 5G NR system-level simulator calibrated against 3GPP NR reference scenarios~\cite{9461188}. It models time--frequency resource allocation, propagation and interference, packet errors, cellular HARQ retransmissions, and NR sidelink Mode~2 communication. We extend 5G-LENA with the anchor--UE and sidelink TWR exchanges required by our schemes to analyze completion time, packet failures, and spatial reuse.
The cellular gNB--UE link operates at \SI{3.5}{\giga\hertz} with \SI{20}{\mega\hertz} bandwidth and \(\mu=1\) (\SI{30}{\kilo\hertz} SCS), while the PC5 sidelink operates at \SI{5.89}{\giga\hertz} with \(\mu=2\) (\SI{60}{\kilo\hertz} SCS). The gNB uses TDMA round-robin scheduling with MCS~4 for ranging, while sidelink uses Mode~2 with fixed MCS~14. We use the 3GPP TR~38.901 Urban-Macro model for Uu and V2V-Highway for sidelink. The Mode-2 resource pool uses 50-RB subchannels, a 10-RB PSCCH allocation, a maximum of three resources per reservation, and resource-reservation periods of 0 and 100 ms. Anchors transmit at 30 dBm for anchor-to-UE communication, while the sidelink UE transmit power is varied across simulation settings for the different PC5 communication range.

% , Scheme~II fallback anchor ranging, Scheme~III adaptive sidelink measurements, and cascading verification.

\subsection{\textbf{Verification Availability (RQ1)}}

RQ1 asks how often the proposed schemes can satisfy their measurement and geometric requirements using the UEs and infrastructure available in the deployment. We measure \emph{verification availability} as the fraction of UEs that can be verified without additional anchor--UE TWR. We first report availability under the real cellular deployment and then use controlled simulations to understand how UE density, sidelink range, dimension, and cooperating-group size affect the result.

\subsubsection{\textbf{Cellular Deployment Geometry}}

Using the OpenCellID and OpenStreetMap deployment described in our methodology, we evaluate whether suitable anchors and cooperating UEs are available under irregular real-world geometry. Scheme~A is the infrastructure-only baseline, where each UE is positioned using TWR measurements to all required anchors~\cite{capkun2006secure}. As shown in \autoref{fig:realdata}, as the UE population increases, Scheme~I and Scheme~III improve from \SI{34.2}{\percent} availability at \(N=1000\) to \SI{81.3}{\percent} at \(N=20000\), approaching the \SI{94.8}{\percent} infrastructure-only baseline. Scheme~II reaches only \SI{7.6}{\percent} at \(N=20000\), indicating that its required three-UE geometry is much harder to satisfy in this deployment. These results show that UE density strongly affects whether the proposed cooperation can be formed in practice.

\begin{figure}[t]
    \centering
    \includegraphics[width=0.95\linewidth]{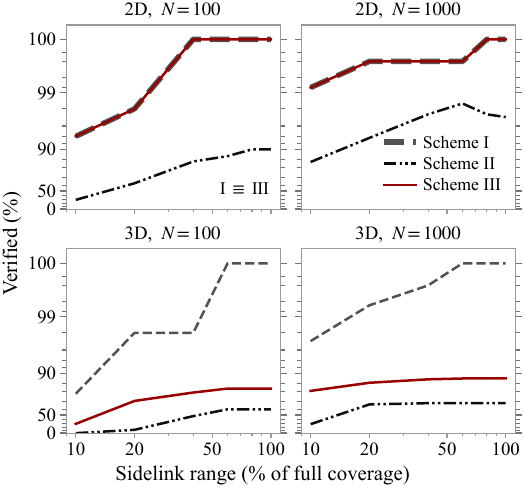}
    \caption{Verification availability versus sidelink range in controlled 2D and 3D deployments. Larger range increases the set of candidate cooperating UEs and improves the probability of satisfying the required geometry.}
    \label{fig:sidelink-range}
\end{figure}

\subsubsection{\textbf{Controlled Geometry}}

To understand the factors behind these results, we next study them independently under a fixed anchor geometry. We place \(N\in\{100,1000\}\) UEs uniformly inside a regular triangle in 2D or a regular tetrahedron in 3D and vary the sidelink range. Increasing UE density or sidelink range gives each UE more candidate cooperating UEs, but verification improves only when their positions also satisfy the required geometry. As shown in \autoref{fig:sidelink-range}, in 2D, Scheme~II reaches nearly \SI{98}{\percent} availability at high density and longer sidelink ranges. In 3D, the geometric requirement becomes more restrictive, and Scheme~III reaches about \SI{88}{\percent} compared with \SI{68.4}{\percent} for Scheme~II. Thus, the number of nearby UEs alone does not determine availability; their relative geometry also matters.

\subsubsection{\textbf{Adaptive Cooperation in Scheme~III}}

We further evaluate whether Scheme~III can recover cases in which the initial cooperating group is insufficient. As shown in \autoref{tab:schemeIII-group-size}, in 3D, increasing the group from two to eight UEs raises verification availability from about \SI{71}{\percent} to \SIrange{87}{89}{\percent} while keeping one anchor--UE TWR per UE. Most of the improvement is obtained by four cooperating UEs. The similar results for \(N=100\) and \(N=1000\) show that the gain comes mainly from adding useful geometric constraints rather than simply increasing the total UE population. Verification availability depends on both the number and relative positions of nearby cooperating UEs.

\begin{table}
\centering
\caption{Scheme~III verification availability in 3D as the cooperating group grows from two to eight UEs, while retaining one anchor--UE TWR per UE.}
\label{tab:schemeIII-group-size}
\begin{tabular}{c|ccccccc}
\toprule
Group size & 2 & 3 & 4 & 5 & 6 & 7 & 8 \\
\midrule
$N=100$  & 70.6 & 77.1 & 80.9 & 83.5 & 84.4 & 86.1 & 86.9 \\
$N=1000$ & 70.8 & 78.1 & 82.2 & 84.5 & 86.0 & 87.3 & 88.5 \\
\bottomrule
\end{tabular}
\end{table}

\begin{figure}[t]
    \centering
    \includegraphics[width=0.95\linewidth]{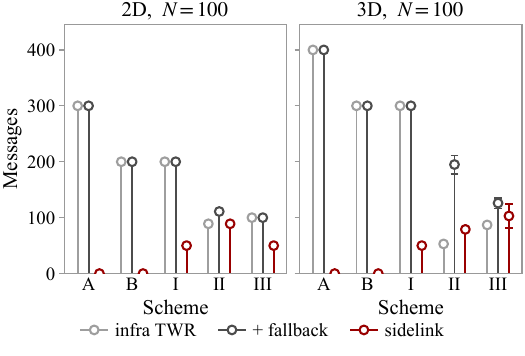}
    \caption{Ranging operations for \(N=100\) UEs. Scheme~II adds fallback anchor TWR when its geometry fails, while Scheme~III adds sidelinks and keeps anchor ranging near one TWR per UE.}
    \label{fig:messagemix100}
\end{figure}

\subsubsection{\textbf{Antenna Directionality and Link Availability}}

Our prototype implementation \autoref{fig:movingRobots} shows that verification availability depends not only on UE and anchor geometry, but also on whether the required ranging links can be established. We evaluate representative configurations under both fixed geometry and random mobility. In the fixed configuration of \autoref{fig:movingRobots}c, all schemes can verify the UEs. Under random mobility in \autoref{fig:movingRobots}a, Scheme~II is available only when the robots satisfy its required geometry. We additionally observed directional behavior from the UWB antennas. In some robot orientations, this prevents reception from all three anchors even when the geometric conditions are satisfied. Scheme~I is less affected because it requires links to only two anchors, as shown in \autoref{fig:movingRobots}d. Schemes~II and~III require links to all three anchors and are therefore more sensitive to antenna orientation and link availability.
\begin{figure}[t]
    \centering
    \includegraphics[width=0.85\linewidth]{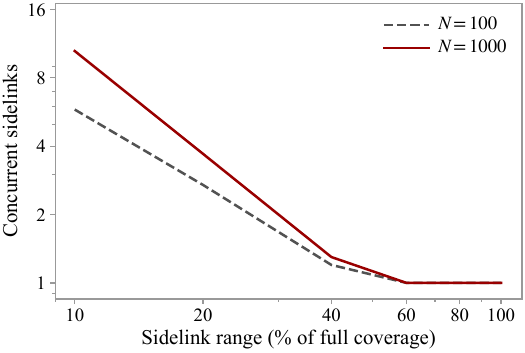}
    \caption{Successful sidelink resource reuse in 5G-LENA for \(N=100\) and \(N=1000\). Reuse decreases as sidelink range increases.}
    \label{fig:latency}
\end{figure}
\subsection{\textbf{System-Level Scalability (RQ2)}}

RQ2 asks whether cooperation reduces the wireless resources required for verification as the UE population grows. For each UE geometry, we first determine the required anchor--UE TWR, fallback anchor TWR, and sidelink TWR operations. We then execute these exchanges in 5G-LENA, where infrastructure packets are scheduled over OFDM symbols and Resource Block Groups and sidelink uses NR Mode~2 resource allocation. 5G-LENA accounts for interference, SINR, and packet decoding when transmissions overlap. We therefore measure both the required TWR operations and the radio resources used to carry them.

\subsubsection{\textbf{Infrastructure Ranging Load}}
We first measure the number of infrastructure TWR operations required after cooperation is applied. \autoref{fig:messagemix100} separates regular anchor--UE TWR, fallback anchor TWR, and sidelink TWR. Scheme~A is the infrastructure-only baseline and performs TWR with all required anchors~\cite{capkun2006secure}. Scheme~B is the single-UE broadcast-assisted baseline and combines one anchor--UE TWR with one-way anchor broadcasts to form non-reducible sum-of-distances constraints~\cite{mumtaz2025trick}. Schemes~II and~III both start with one anchor--UE TWR per UE but differ when the initial cooperating group does not satisfy the verification requirements. Scheme~II falls back to additional anchor TWR, increasing its infrastructure load. Scheme~III instead adds cooperating UEs and sidelink TWR, keeping the infrastructure load close to one anchor--UE TWR per UE in both 2D and 3D. We observe the same behavior for \(N=1000\), showing that the reduction in infrastructure ranging is preserved as the UE population grows.

\subsubsection{\textbf{Sidelink Overhead and Resource Reuse}}

Reducing anchor ranging introduces additional sidelink TWR, particularly for Scheme~III, where a group of \(m\) UEs may require up to \(\binom{m}{2}\) pairwise measurements. We therefore measure the radio resources consumed by these exchanges rather than counting each sidelink TWR as a separate allocation. In 5G-LENA, sidelink pairs may reuse the same Mode~2 time--frequency resources when their mutual interference is low enough for both transmissions to decode successfully.
\autoref{fig:latency} shows how this reuse changes with sidelink range. At a sidelink range of \SI{10}{\percent} of the anchor-TWR range, at least six sidelink TWR exchanges can share the same resources for both \(N=100\) and \(N=1000\). Reuse decreases as sidelink range grows because transmissions interfere over a larger area, approaching one exchange near full coverage. Thus, sidelink resource use grows much more slowly than the number of sidelink measurements.

\begin{figure}[t]
    \centering
    \includegraphics[width=0.85\linewidth]{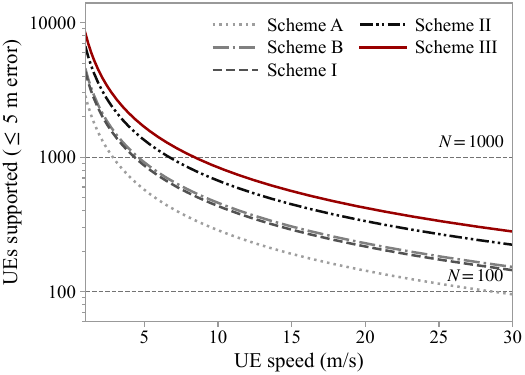}
    \caption{Supported UE mobility under a \SI{5}{\metre} position-change budget. Shorter verification cycles allow faster UEs to obtain a new verified position before exceeding the budget.}
    \label{fig:mobility}
\end{figure}
\subsection{\textbf{Verification Latency and Mobility (RQ3)}}

RQ3 asks whether reducing infrastructure ranging shortens the time needed to obtain a new verified position and therefore supports faster-moving UEs. We use 5G-LENA to measure a verification cycle from the time ranging requests are issued until the required measurements are completed. We allow different anchors to operate on separate frequencies, so ranging at different anchors can proceed in parallel. This gives the infrastructure-only baseline the same inter-anchor parallelism as the cooperative schemes. UEs assigned to the same anchor must still share its available resources, so completion time is determined by the anchor with the largest ranging load.

\subsubsection{\textbf{Verification Latency}}

At \(N=1000\), the busiest anchor serves about \(1000\) TWR operations for Scheme~A, \(430\) for Scheme~II, and \(350\) for Scheme~III. Each TWR occupies \(40\) OFDM symbols~\cite{vrange} and takes \SI{1.43}{\milli\second} at \SI{30}{\kilo\hertz} subcarrier spacing, giving verification times of \SI{1429}{\milli\second}, \SI{620}{\milli\second}, and \SI{502}{\milli\second} before channel losses. 5G-LENA then accounts for failed cellular transmissions through HARQ retransmissions. These increase the required transmission time by approximately \(1.19\)--\(1.22\times\), resulting in verification times of \SI{1746}{\milli\second}, \SI{750}{\milli\second}, and \SI{596}{\milli\second}, respectively. Thus, channel losses increase the absolute verification time but preserve the advantage of reducing anchor--UE TWR.

\subsubsection{\textbf{Supported UE Mobility}}

A verified position becomes stale as the UE moves. If a UE may move at most \(e\) metres before obtaining a new verified position, a verification cycle of duration \(T\) supports a maximum speed of \(v_{\max}=e/T\). For \(N=1000\) and a \SI{5}{\metre} movement budget, \autoref{fig:mobility} shows that Scheme~A supports up to \SI{2.9}{\metre\per\second}, compared with \SI{6.7}{\metre\per\second} for Scheme~II and \SI{8.4}{\metre\per\second} for Scheme~III.

\subsection{\textbf{Verification under Measurement Noise (RQ4)}}
\label{sec:rq4}

RQ4 evaluates how real ranging noise affects verification and how well the resulting uncertainty limits adversarial position manipulation. The formal security result considers noiseless measurements, where the feasible region can collapse to the true position. In our prototype, we instead treat threshold-based verification as a practical operating rule and evaluate it empirically using benign measurements and controlled positive-delay attacks.

\begin{figure}[t]
    \centering
    \includegraphics[width=0.85\linewidth]{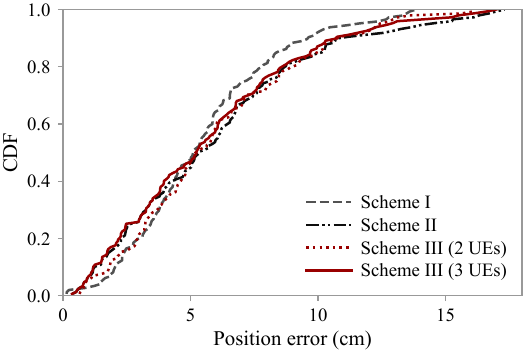}
    \caption{Position-error CDF relative to video ground truth for the four evaluated UWB configurations.}
    \label{fig:rq4-position-error}
\end{figure}
\subsubsection{\textbf{Positioning Accuracy}}

\autoref{fig:rq4-position-error} shows the position-error CDF relative to video ground truth. All four evaluated configurations achieve a median error of approximately \SI{5}{\centi\metre}, with the 90th percentile below \SI{12}{\centi\metre}. Their similar error distributions show that replacing part of the anchor--UE ranging with sidelink and TWR--broadcast measurements does not noticeably reduce positioning accuracy.

\subsubsection{\textbf{Benign Verification Region}}

We next compute the feasible region \(\mathcal C_i\) consistent with the selected measurements. Anchor--UE TWR provides constraints relative to fixed anchors, TWR--broadcast measurements add ellipsoidal infrastructure constraints, and sidelink TWR couples the feasible positions of cooperating UEs. Under benign measurements, the resulting region has a diameter of approximately \SI{50}{\centi\metre}. We accept UE~\(i\) when
\(\operatorname{diam}(\mathcal C_i)\leq\tau.\)
We calibrate \(\tau=\SI{60}{\centi\metre}\) from benign measurements. Over 150 benign rounds, this threshold produces no false rejections, corresponding to an FRR of \(0\%\). The largest benign residual is \SI{57}{\centi\metre}, remaining below the verification threshold.
\begin{figure}[t]
    \centering
    \includegraphics[width=0.85\linewidth]{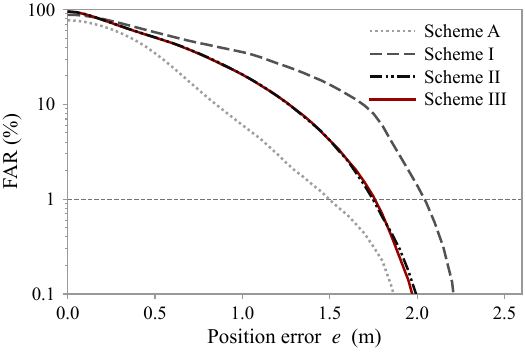}
    \caption{False acceptance rate versus realized position error at \(\tau=\SI{60}{\centi\metre}\). Schemes~II and~III closely track each other, while Scheme~I has the longest false-acceptance tail.}
    \label{fig:rq4-far}
\end{figure}
\subsubsection{\textbf{Verification under Delay Attacks}}
We introduce controlled positive delays and record the resulting position error and verification outcome. In each trial, we sample a false target uniformly within the anchor triangle and add the minimum non-negative delay needed to make each measurement consistent with that target, leaving unchanged any measurement that would require reduction. We run \(36{,}000\) trials (\(12{,}000\) per robot across three robots) and independently sample per-link ranging noise by bootstrapping the measured residuals. For a required position error \(e\), we define
\[
\mathrm{FAR}(\tau,e)
=
\Pr\!\left[
\operatorname{diam}(\mathcal C_i)\leq\tau
\;\cap\;
\|\widehat{\mathbf p}_i-\mathbf p_i\|\geq e
\,\middle|\,
\text{attack}
\right],
\]
the fraction of attack trials that remain accepted while producing a displacement of at least \(e\). \autoref{fig:rq4-far} shows that FAR decreases rapidly with position error. Scheme~A provides the strongest confinement, while Schemes~II and~III have nearly identical FAR despite using only one anchor--UE TWR per UE, showing that their TWR--broadcast and sidelink constraints recover much of the lost confinement. By approximately \SI{2}{\metre}, Schemes~A, II, and III reach the \(0.1\%\) floor shown in the figure. Scheme~I has the longest tail because its third geometric reference is another mobile UE.

\subsection{\textbf{Cascading Cooperation (RQ5)}}

RQ5 asks whether verified UEs can help extend secure positioning to additional nearby UEs. We evaluate this in 5G-LENA by starting with a set of UEs that can be verified directly from the infrastructure. These verified UEs then provide local references for neighboring UEs through sidelink TWR. Newly verified UEs can in turn assist other nearby UEs. We restrict verification to a single hop from a verified reference so that ranging error does not accumulate across a long chain.

\subsubsection{\textbf{Communication Load}}

As verification moves away from the infrastructure, sidelink communication becomes the main resource cost. In our 5G-LENA deployment, about ten sufficiently separated sidelink exchanges can reuse the same wireless resources. Scheme~III requires about \(1.5\) sidelink rangings per UE on average. This added sidelink load determines how many additional UEs can be verified once already verified UEs are reused as local references.

\subsubsection{\textbf{Mobility under Cascading}}

The lower sidelink load also shortens the time required to verify additional UEs. Under a \SI{5}{\metre} position-change budget, Scheme~III supports UE speeds of approximately \SI{24}{\metre\per\second}, compared with approximately \SI{12}{\metre\per\second} for Scheme~A. Beyond this point, increasing the number or speed of UEs requires more sidelink exchanges than can be supported by the available resource reuse, making sidelink capacity the new scalability limit.

% In this setting, sidelink capacity becomes the bottleneck. Spatial reuse supports about ten concurrent sidelink transmissions, so performance depends mainly on the number of sidelink messages required per UE. Scheme III requires about \num{1.5} rangings per UE, compared with three for Scheme A. As a result, Scheme III generates roughly half the sidelink load and sustains about twice the mobility: approximately \SI{24}{\metre\per\second} versus \SI{12}{\metre\per\second} for Scheme A under a \SI{5}{\metre} error budget. Beyond this point, additional UEs or higher speeds contend for the same reuse capacity, making sidelink parallelism the scalability limit.
\section{Related Work}
\label{sec:related}

\subsubsection{\textbf{Secure ranging and position verification}}
Distance bounding underlies secure location verification and Verifiable Multilateration (VM)~\cite{brands1993distance,Sastry_Secure_Verification,Dave_Singlee_location_DB,capkun2006secure}. Recent physical-layer designs and standards strengthen ranging against distance-reduction attacks in UWB, Wi-Fi, 5G, and satellite systems~\cite{UWB802.15.4z,IEEE80211az2022,Apple_HRP,UWB-PR,vrange,leo-range}. VM typically verifies each UE using several trusted anchors. \name\ instead determines when dedicated anchor--UE TWR can be replaced by scalable sidelink and broadcast measurements, including where sidelink-only replacement fails under joint manipulation. Secure two-way ranging to one reference can be combined with one-way broadcasts from another to obtain a non-reducible sum-of-distances constraint. TRICK uses this property with GNSS broadcasts to form ellipsoidal constraints and reduce bidirectional reference links~\cite{mumtaz2025trick}. \name\ extends this idea to cooperative verification by combining TWR--broadcast constraints with sidelink TWR to secure multiple mobile UEs jointly.
\smallskip

\subsubsection{\textbf{Cooperative localization}}
Cooperative localization uses peer-to-peer measurements to improve coverage and accuracy~\cite{patwari2005,wymeersch2009cooperative}, while prior security work studies corrupted nodes and adversarial communication~\cite{park2008attack}. Our setting instead assumes authenticated, non-reducible measurements but allows coordinated delay attacks on multiple honest UEs, which can preserve their relative formation~\cite{yang2023location,gnss-wasp}. \name\ therefore verifies the joint UE configuration relative to fixed infrastructure.
\smallskip

\subsubsection{\textbf{Spoofing detection and auxiliary defenses}}
GNSS spoofing defenses use spatial diversity~\cite{Nils2011requirements}, inertial sensing~\cite{Aanjhan_SemperFi,Aircraft_Spoofing_detection_INS}, signal processing~\cite{Srdjan_Spree,Li2022GNSSSD,Xiao2019GNSSSD}, opportunistic signals~\cite{Opportunistic_signal_GNSS_Spoofing_Detection}, and independent timing~\cite{anderson2025time,panos_time_transfer}. These methods are complementary to \name, which derives position integrity from the geometry of non-reducible measurements while reducing dedicated infrastructure ranging.
\smallskip

\subsubsection{\textbf{Onboard and sensor-based localization}}
Onboard localization uses inertial navigation, LiDAR, visual SLAM, and sensor fusion, but these do not inherently provide position integrity. Inertial sensors can be affected by signal injection~\cite{son2015rocking,trippel2017walnut,tu2018injected}, LiDAR by optical spoofing and scan-matching attacks~\cite{sato2024lidar,nagata2025slamspoof}, visual SLAM by adversarial environmental changes~\cite{chen2024adversary}, and sensor fusion by GPS spoofing~\cite{shen2020drift,GhostNavigator}. In contrast, \name\ derives integrity from authenticated, non-reducible ranging measurements and their geometry.
\section{Discussion}
\label{sec:discussion}

\subsubsection{\textbf{Physical-Layer Security}}

Our guarantees rely on secure ranging that prevents or bounds distance reduction. An attacker may relay, replay, manipulate, or delay wireless signals, but cannot arbitrarily reduce the resulting TWR distance. Our prototype uses the secure ranging PHY of IEEE~802.15.4z, which includes mechanisms designed to prevent distance-reduction attacks. The same non-reduction property is also provided by provably secure ranging designs \cite{leo-range, Apple_HRP, vrange, UWB-PR}. The geometric guarantees therefore apply to ranging implementations that preserve this property.

\subsubsection{\textbf{Distributed Attack Surface}}

Cooperation reduces infrastructure ranging and improves scalability by using sidelink and broadcast measurements that can be shared across UEs. Its effectiveness therefore depends on the availability of suitable cooperating UEs and reliable wireless links. When sidelink conditions are unfavorable, the system can select alternative neighbors or fall back to additional anchor--UE TWR. Similarly, anchor broadcasts provide efficient one-to-many measurements, and redundant anchors can be used when a broadcast is unavailable. These mechanisms allow the system to trade additional measurements for robustness without changing the underlying verification design.

\subsubsection{\textbf{Communication Scalability}}

The number of verification measurements does not directly determine infrastructure cost. A single anchor broadcast can serve many UEs, and geographically separated sidelink pairs can reuse the same time--frequency resources. The schemes can therefore add geometric constraints without requiring a dedicated infrastructure exchange for every measurement. Secure ranging provides the required non-reduction property, while cooperation reduces how often dedicated anchor--UE TWR is needed.

\section{Conclusion}

We presented \name, a cooperative secure-positioning framework that reduces dedicated anchor--UE ranging while preserving position integrity. We showed when sidelink TWR can safely replace anchor--UE TWR and proved where sidelink-only replacement fails. We then used one-way broadcasts and region containment to reduce the requirement to one anchor--UE TWR per UE. The main security results are proved geometrically and mechanized in Lean~4. Our UWB prototype and 5G-LENA evaluation show that the approach remains effective under ranging noise, mobility, channel effects, and resource constraints. These results demonstrate that secure positioning can scale by combining fixed infrastructure with cooperative UE measurements.

\section{Acknowledgements}
This paper was edited for grammar using LLMs.

\bibliographystyle{plain}
\bibliography{reference}
\newpage

\appendix
\section{Mechanized Security Proofs}
\label{sec:mechanized}

We mechanize the security arguments in Lean~4 by directly encoding the measurement and geometric checks used by the verifier. Let \(\mathbf p_i\) denote the true position of UE~\(i\) and \(\widehat{\mathbf p}_i\) its measured position. Under the delay-only model, anchor--UE TWR, sidelink TWR, and TWR--broadcast measurements may remain unchanged or increase, but cannot decrease. 

\smallskip
\subsubsection{\textbf{Scheme I 2D: 2 UEs with 1 Sidelink (TWR Only)}}
\label{app:scon-proof}

For the 2D configuration of \autoref{ssec:one-sidelink}, the geometric checks require
\[
\widehat{\mathbf p}_1
\in
\operatorname{int}
\triangle(\mathbf a_1,\widehat{\mathbf p}_2,\mathbf a_3),
\qquad
\widehat{\mathbf p}_2
\in
\operatorname{int}
\triangle(\mathbf a_2,\widehat{\mathbf p}_1,\mathbf a_3).
\]
Equivalently, the measured positions admit positive barycentric representations
\begin{align}
\widehat{\mathbf p}_1
&=
\alpha_1\mathbf a_1+
\beta_1\mathbf a_3+
\gamma_1\widehat{\mathbf p}_2,
\\
\widehat{\mathbf p}_2
&=
\alpha_2\mathbf a_2+
\beta_2\mathbf a_3+
\gamma_2\widehat{\mathbf p}_1,
\end{align}
where
\[
\alpha_i,\beta_i,\gamma_i>0,
\qquad
\alpha_i+\beta_i+\gamma_i=1.
\]
Here, \(\gamma_i\) is the barycentric weight assigned to the other UE. Consequently,
\[
0<\gamma_1<1,
\qquad
0<\gamma_2<1.
\]

These geometric relations are combined with the five measurements of Scheme~I: two anchor--UE TWRs per UE and one shared sidelink TWR. Under the delay-only model,
\begin{align}
\|\mathbf p_1-\mathbf a_1\|
&\le \|\widehat{\mathbf p}_1-\mathbf a_1\|,
&
\|\mathbf p_1-\mathbf a_3\|
&\le \|\widehat{\mathbf p}_1-\mathbf a_3\|,
\nonumber\\
\|\mathbf p_2-\mathbf a_2\|
&\le \|\widehat{\mathbf p}_2-\mathbf a_2\|,
&
\|\mathbf p_2-\mathbf a_3\|
&\le \|\widehat{\mathbf p}_2-\mathbf a_3\|,
\\
\|\mathbf p_1-\mathbf p_2\|
&\le
\|\widehat{\mathbf p}_1-\widehat{\mathbf p}_2\|.
\nonumber
\end{align}

Intuitively, the two anchor--UE measurements constrain each UE relative to fixed infrastructure, while the sidelink couples the remaining motion of the pair. The UEs therefore cannot move jointly to a false configuration without reducing at least one selected distance.

Formally, define
\[
\mathbf x_1=\mathbf p_1-\widehat{\mathbf p}_1,
\qquad
\mathbf x_2=\mathbf p_2-\widehat{\mathbf p}_2.
\]
The two containment relations and five non-reduction inequalities imply
\begin{align}
\boxed{
\begin{aligned}
&\gamma_2(1-\gamma_1)\|\mathbf x_1\|^2
+
\gamma_1(1-\gamma_2)\|\mathbf x_2\|^2
\\
&\qquad+
\gamma_1\gamma_2
\|\mathbf x_1-\mathbf x_2\|^2
\le 0.
\end{aligned}}
\label{eq:two-ue-mechanized-closure}
\end{align}
All terms on the left are non-negative, and the first two coefficients are strictly positive. Therefore,
\[
\mathbf x_1=\mathbf x_2=\mathbf 0,
\]
which gives
\[
\widehat{\mathbf p}_1=\mathbf p_1,
\qquad
\widehat{\mathbf p}_2=\mathbf p_2.
\]
Thus, any false pair satisfying the geometric checks must reduce at least one of the five selected TWR distances, which is incompatible with the delay-only model. The Lean theorem shown in Figure~\ref{lst:LeanSchemeI} mirrors these conditions.

\begin{figure}[t]
\begin{lstlisting}[style=leanone]
-- Scheme I 2D
theorem SchemeOne2D.secure
    -- geometric checks
    (hc1 : ∃ α β γ : ℝ,
      0 < α ∧ 0 < β ∧ 0 < γ ∧
      α + β + γ = 1 ∧
      p1hat = α • a1 + β • a3 + γ • p2hat)
    (hc2 : ∃ α β γ : ℝ,
      0 < α ∧ 0 < β ∧ 0 < γ ∧
      α + β + γ = 1 ∧
      p2hat = α • a2 + β • a3 + γ • p1hat)

    -- four anchor--UE TWRs
    (e1a : ‖p1 - a1‖ ≤ ‖p1hat - a1‖)
    (e1c : ‖p1 - a3‖ ≤ ‖p1hat - a3‖)
    (e2b : ‖p2 - a2‖ ≤ ‖p2hat - a2‖)
    (e2c : ‖p2 - a3‖ ≤ ‖p2hat - a3‖)

    -- shared sidelink TWR
    (es : ‖p1 - p2‖ ≤ ‖p1hat - p2hat‖) :
    p1hat = p1 ∧ p2hat = p2
\end{lstlisting}
\caption{Two UEs, three anchors, and one shared sidelink TWR.}
\label{lst:LeanSchemeI}
\end{figure}

\textbf{Scheme I Extension to 3D.}
The cooperative closure in \autoref{eq:two-ue-mechanized-closure} does not depend on the ambient dimension. In 3D, only the local geometric check changes. Each UE performs TWR with three anchors, and triangle containment becomes tetrahedral containment. For example,
\[
\widehat{\mathbf p}_1
\in
\operatorname{int}
\operatorname{Tet}
(\mathbf a_1,\mathbf a_3,\mathbf a_4,\widehat{\mathbf p}_2)
\]
is represented as
\[
\widehat{\mathbf p}_1
=
\alpha_1\mathbf a_1+
\beta_1\mathbf a_3+
\delta_1\mathbf a_4+
\gamma_1\widehat{\mathbf p}_2,
\]
with
\[
\alpha_1,\beta_1,\delta_1,\gamma_1>0,
\qquad
\alpha_1+\beta_1+\delta_1+\gamma_1=1,
\]
and analogously for UE~2. The three anchor--UE constraints yield the same local non-reduction relation parameterized by \(\gamma_i\), and the shared sidelink gives the same joint closure in \autoref{eq:two-ue-mechanized-closure}. Thus, 3D adds one anchor term to each containment relation without changing the cooperative argument.

\smallskip
\subsubsection{\textbf{Negative Result: One Anchor--UE TWR per UE Is Insufficient}}
\label{app:sidelink-impossibility}

We show that replacing a second anchor--UE TWR with additional sidelinks alone does not preserve position integrity. Consider three anchors \(\mathbf a_1,\mathbf a_2,\mathbf a_3\) forming an equilateral infrastructure triangle
\[
\mathcal T=\triangle(\mathbf a_1,\mathbf a_2,\mathbf a_3),
\]
centered at the origin and normalized so that
\[
\|\mathbf a_i\|=1,
\qquad
\mathbf a_1+\mathbf a_2+\mathbf a_3=\mathbf 0.
\]
UE~\(i\) performs TWR only with anchor \(\mathbf a_i\), while the three UEs perform all three pairwise sidelink TWRs.

We construct an explicit false measured configuration that satisfies the geometric checks while enlarging every selected distance. Let the true positions be
\[
\mathbf p_i=r\,\mathbf a_i,
\qquad
i\in\{1,2,3\},
\]
where \(0<r<1\). Define the false measured positions by a common rotation and small outward scaling,
\[
\widehat{\mathbf p}_i
=
R\,Q_\theta\mathbf a_i,
\qquad
i\in\{1,2,3\},
\]
where \(Q_\theta\) is a planar rotation by a nonzero angle \(\theta\), and \(R>r\) is sufficiently close to \(r\).

The true configuration satisfies the geometric checks. For every cyclic permutation \((i,j,k)\) of \((1,2,3)\),
\[
\mathbf p_i
=
\frac{3r}{2+r}\,\mathbf a_i
+
\frac{1-r}{2+r}\,\mathbf p_j
+
\frac{1-r}{2+r}\,\mathbf p_k.
\]
The coefficients are strictly positive for \(0<r<1\) and sum to one, so
\[
\mathbf p_i
\in
\operatorname{int}
\triangle(\mathbf a_i,\mathbf p_j,\mathbf p_k).
\]
Since \(0<r<1\), each \(\mathbf p_i\) also lies strictly inside \(\mathcal T\), and the UE triangle is non-degenerate with the same cyclic order as the infrastructure triangle.

The false configuration is a small perturbation of this strict configuration. Strict containment, non-degeneracy, and cyclic ordering are open conditions, so a sufficiently small nonzero rotation at \(R=r\) preserves all geometric checks. By continuity, the checks remain satisfied for \(R>r\) sufficiently close to \(r\). Hence,
\[
\widehat{\mathbf p}_i\in\operatorname{int}\mathcal T,
\qquad
\widehat{\mathbf p}_i
\in
\operatorname{int}
\triangle(\mathbf a_i,\widehat{\mathbf p}_j,\widehat{\mathbf p}_k)
\]
for every cyclic \((i,j,k)\). The measured UE triangle remains non-degenerate and preserves its cyclic order because \(\mathbf x\mapsto(R/r)Q_\theta\mathbf x\) preserves orientation.

\textbf{Assigned anchor--UE TWRs:}
For the true configuration,
\[
\|\mathbf p_i-\mathbf a_i\|=1-r.
\]
For the false measured configuration,
\[
\|\widehat{\mathbf p}_i-\mathbf a_i\|^2
=
\|RQ_\theta\mathbf a_i-\mathbf a_i\|^2
=
1+R^2-2R\cos\theta.
\]
At \(R=r\), every nonzero rotation gives
\[
1+r^2-2r\cos\theta>(1-r)^2
\]
because \(\cos\theta<1\). After choosing a sufficiently small nonzero \(\theta\) that preserves the geometric checks, continuity allows \(R>r\) to be chosen sufficiently close to \(r\) such that
\[
\|\widehat{\mathbf p}_i-\mathbf a_i\|
>
\|\mathbf p_i-\mathbf a_i\|,
\qquad
i=1,2,3.
\]

\textbf{Sidelink TWRs.}
For every pair \(i\neq j\),
\[
\|\mathbf p_i-\mathbf p_j\|
=
r\|\mathbf a_i-\mathbf a_j\|,
\]
while
\[
\|\widehat{\mathbf p}_i-\widehat{\mathbf p}_j\|
=
R\|Q_\theta(\mathbf a_i-\mathbf a_j)\|
=
R\|\mathbf a_i-\mathbf a_j\|.
\]
Since \(R>r\),
\[
\|\widehat{\mathbf p}_i-\widehat{\mathbf p}_j\|
>
\|\mathbf p_i-\mathbf p_j\|,
\qquad
i\neq j.
\]

Therefore, the measured configuration is false while satisfying all geometric checks, and every selected anchor--UE and sidelink TWR distance is strictly enlarged:
\begin{equation}
\boxed{
\begin{aligned}
&(\widehat{\mathbf p}_1,\widehat{\mathbf p}_2,\widehat{\mathbf p}_3)
\neq
(\mathbf p_1,\mathbf p_2,\mathbf p_3),
\\
&\|\widehat{\mathbf p}_i-\mathbf a_i\|
>
\|\mathbf p_i-\mathbf a_i\|,
\qquad i=1,2,3,
\\
&\|\widehat{\mathbf p}_i-\widehat{\mathbf p}_j\|
>
\|\mathbf p_i-\mathbf p_j\|,
\qquad i\neq j.
\end{aligned}
}
\label{eq:three-ue-sidelink-counterexample}
\end{equation}
No selected measurement is reduced, so the false configuration is compatible with the delay-only model. One anchor--UE TWR per UE together with sidelink TWR alone is therefore insufficient for secure cooperative position verification.

For example, with \(r=0.50\), \(R=0.51\), and \(\theta=10^\circ\), each anchor--UE TWR increases from \(0.5000\) to approximately \(0.5056\), while each sidelink distance increases from approximately \(0.8660\) to \(0.8833\).

\smallskip
\subsubsection{\textbf{Scheme II 2D: 3 UEs with Pairwise Sidelinks (TWR + BRD)}}
\label{appendix:brd}

We next mechanize the 2D broadcast-assisted construction. Let \(\mathbf p_i\) denote the true position of UE~\(i\) and \(\widehat{\mathbf p}_i\) its measured position.
\begin{figure*}[t]
\centering
\begin{lstlisting}[style=leanone]
-- Scheme II 2D

-- Strict interior of triangle (a,b,c)
def StrictTri (p a b c : F) : Prop :=
  ∃ α β γ : ℝ, 0 < α ∧ 0 < β ∧ 0 < γ ∧
  α + β + γ = 1 ∧
  p = α • a + β • b + γ • c

-- 2D geometric checks
def Structural2D (a1 a2 a3 p1hat p2hat p3hat : F) : Prop :=
  StrictTri p1hat a1 p2hat p3hat ∧
  StrictTri p2hat a2 p3hat p1hat ∧
  StrictTri p3hat a3 p1hat p2hat ∧
  LinearIndependent ℝ ![p2hat - p1hat, p3hat - p1hat]

theorem Schemetwo2D.secure
    [FiniteDimensional ℝ F]
    (hdim : Module.finrank ℝ F = 2)
    -- geometric checks
    (hstruct : Structural2D a1 a2 a3 p1hat p2hat p3hat)
    -- one anchor--UE TWR per UE
    (tw1 : ‖p1 - a1‖ ≤ ‖p1hat - a1‖)
    (tw2 : ‖p2 - a2‖ ≤ ‖p2hat - a2‖)
    (tw3 : ‖p3 - a3‖ ≤ ‖p3hat - a3‖)
    -- two TWR--broadcast constraints per UE
    (b1b : ‖p1 - a1‖ + ‖p1 - a2‖ ≤ ‖p1hat - a1‖ + ‖p1hat - a2‖)
    (b1c : ‖p1 - a1‖ + ‖p1 - a3‖ ≤ ‖p1hat - a1‖ + ‖p1hat - a3‖)
    (b2a : ‖p2 - a2‖ + ‖p2 - a1‖ ≤ ‖p2hat - a2‖ + ‖p2hat - a1‖)
    (b2c : ‖p2 - a2‖ + ‖p2 - a3‖ ≤ ‖p2hat - a2‖ + ‖p2hat - a3‖)
    (b3a : ‖p3 - a3‖ + ‖p3 - a1‖ ≤ ‖p3hat - a3‖ + ‖p3hat - a1‖)
    (b3b : ‖p3 - a3‖ + ‖p3 - a2‖ ≤ ‖p3hat - a3‖ + ‖p3hat - a2‖)
    -- pairwise sidelink TWRs
    (s12 : ‖p1 - p2‖ ≤ ‖p1hat - p2hat‖)
    (s23 : ‖p2 - p3‖ ≤ ‖p2hat - p3hat‖)
    (s31 : ‖p3 - p1‖ ≤ ‖p3hat - p1hat‖) :
    p1hat = p1 ∧ p2hat = p2 ∧ p3hat = p3
\end{lstlisting}
\caption{2D security theorem for three UEs and three infrastructure anchors.}
\label{lst:twrbr2d}
\end{figure*}

The geometric checks require the three measured UE positions to form a non-degenerate triangle and satisfy
\[
\widehat{\mathbf p}_1
\in
\operatorname{int}
\triangle(\mathbf a_1,\widehat{\mathbf p}_2,\widehat{\mathbf p}_3),
\]
\[
\widehat{\mathbf p}_2
\in
\operatorname{int}
\triangle(\mathbf a_2,\widehat{\mathbf p}_3,\widehat{\mathbf p}_1),
\qquad
\widehat{\mathbf p}_3
\in
\operatorname{int}
\triangle(\mathbf a_3,\widehat{\mathbf p}_1,\widehat{\mathbf p}_2).
\]
Lean represents strict interior containment using positive barycentric coordinates. For example,
\[
\widehat{\mathbf p}_1
=
\alpha_1\mathbf a_1
+
\beta_1\widehat{\mathbf p}_2
+
\gamma_1\widehat{\mathbf p}_3,
\]
where
\[
\alpha_1,\beta_1,\gamma_1>0,
\qquad
\alpha_1+\beta_1+\gamma_1=1,
\]
with analogous representations for UE~2 and UE~3. Non-degeneracy of the measured UE triangle is represented by linear independence of
\[
\widehat{\mathbf p}_2-\widehat{\mathbf p}_1
\quad\text{and}\quad
\widehat{\mathbf p}_3-\widehat{\mathbf p}_1.
\]

The measurement assumptions correspond directly to Scheme~II. Each UE performs one anchor--UE TWR, obtains two TWR--broadcast constraints using the other two anchors, and performs sidelink TWR with the other two UEs. Under the delay-only model, the anchor--UE TWR of UE~\(i\) satisfies
\[
\|\mathbf p_i-\mathbf a_i\|
\le
\|\widehat{\mathbf p}_i-\mathbf a_i\|.
\]
Each TWR--broadcast constraint involving the assigned TWR anchor \(\mathbf a_i\) and another anchor \(\mathbf a_k\), \(k\neq i\), satisfies
\[
\|\mathbf p_i-\mathbf a_i\|
+
\|\mathbf p_i-\mathbf a_k\|
\le
\|\widehat{\mathbf p}_i-\mathbf a_i\|
+
\|\widehat{\mathbf p}_i-\mathbf a_k\|,
\]
and each sidelink TWR satisfies
\[
\|\mathbf p_i-\mathbf p_j\|
\le
\|\widehat{\mathbf p}_i-\widehat{\mathbf p}_j\|.
\]

Define the displacement of UE~\(i\) by
\[
\mathbf x_i
=
\mathbf p_i-\widehat{\mathbf p}_i,
\]
and let
\[
\overline{\mathbf v}
=
\frac{\mathbf v}{\|\mathbf v\|}
\]
denote the unit direction of a nonzero vector. Convexity of the distance function converts the non-reduction constraints into linear inequalities at the measured configuration. An anchor--UE TWR gives
\[
\left\langle
\overline{\widehat{\mathbf p}_i-\mathbf a_i},
\mathbf x_i
\right\rangle
\le 0,
\]
a TWR--broadcast constraint involving \(\mathbf a_i\) and \(\mathbf a_k\) gives
\[
\left\langle
\overline{\widehat{\mathbf p}_i-\mathbf a_i}
+
\overline{\widehat{\mathbf p}_i-\mathbf a_k},
\mathbf x_i
\right\rangle
\le 0,
\]
and a sidelink TWR gives
\[
\left\langle
\overline{\widehat{\mathbf p}_i-\widehat{\mathbf p}_j},
\mathbf x_i-\mathbf x_j
\right\rangle
\le 0.
\]
Thus, every selected measurement constrains the joint displacement to a non-increasing half-space.

The geometric checks provide the complementary property. They imply strictly positive weights \(\lambda_e>0\) on the twelve measurement directions \(\mathbf n_e\), consisting of three anchor--UE TWR directions, six TWR--broadcast directions, and three sidelink directions, such that
\[
\sum_{e=1}^{12}\lambda_e\mathbf n_e=\mathbf 0.
\]
Let
\[
\mathbf X=(\mathbf x_1,\mathbf x_2,\mathbf x_3)
\]
denote the joint displacement. Combining this relation with the measurement inequalities gives
\begin{equation}
\boxed{
0
=
\left\langle
\sum_{e=1}^{12}\lambda_e\mathbf n_e,\mathbf X
\right\rangle
=
\sum_{e=1}^{12}
\lambda_e
\langle\mathbf n_e,\mathbf X\rangle .
}
\label{eq:twr-br-joint-closure}
\end{equation}
Each inner product is non-positive and every \(\lambda_e\) is strictly positive. Therefore,
\[
\langle\mathbf n_e,\mathbf X\rangle=0,
\qquad
e=1,\ldots,12.
\]

In particular, the two TWR--broadcast constraints of each UE are tight. The containment geometry and non-degenerate measured UE triangle imply that their two directions are linearly independent. Since the position space is two-dimensional, the only displacement orthogonal to both is zero. Hence,
\[
\mathbf x_1=\mathbf x_2=\mathbf x_3=\mathbf 0,
\]
and therefore
\[
\widehat{\mathbf p}_1=\mathbf p_1,\qquad
\widehat{\mathbf p}_2=\mathbf p_2,\qquad
\widehat{\mathbf p}_3=\mathbf p_3.
\]
Thus, any false configuration satisfying the geometric checks must reduce at least one selected anchor--UE TWR, sidelink TWR, or TWR--broadcast measurement, which is incompatible with the delay-only model. The corresponding Lean theorem present the same geometric and measurement conditions in Figure~\ref{lst:twrbr2d}.

\smallskip
\textbf{Scheme II Extension to 3D. }
The 3D construction uses four cooperating UEs and four infrastructure anchors. Each UE performs TWR with one distinct anchor, receives broadcasts from the remaining three anchors, and performs sidelink TWR with the other three UEs. This gives four anchor--UE TWRs, twelve TWR--broadcast constraints, and six sidelink TWRs.

Each measured UE position must lie strictly inside the tetrahedron formed by its assigned TWR anchor and the other three measured UE positions, and the UE configuration must be non-degenerate. Unlike the 2D case, tetrahedral containment alone does not rule out every joint displacement of the four UEs. The verifier therefore also checks the directions induced by the selected anchor--UE TWR, TWR--broadcast, and sidelink measurements.

These directions must satisfy two conditions. First, they must admit strictly positive balancing weights, so the non-reduction inequalities cannot all permit motion in the same joint direction. Second, their joint direction matrix must have rank~\(12\), corresponding to the twelve displacement coordinates of four UEs in 3D. Full rank ensures that no nonzero joint UE displacement remains once all measurement inequalities are tight. Both checks use only the known anchor positions and measured UE positions and require no additional ranging.

Under the delay-only model, each assigned anchor--UE TWR satisfies
\[
\|\mathbf p_i-\mathbf a_i\|
\le
\|\widehat{\mathbf p}_i-\mathbf a_i\|,
\]
each TWR--broadcast constraint with another anchor \(\mathbf a_k\), \(k\neq i\), satisfies
\[
\|\mathbf p_i-\mathbf a_i\|
+
\|\mathbf p_i-\mathbf a_k\|
\le
\|\widehat{\mathbf p}_i-\mathbf a_i\|
+
\|\widehat{\mathbf p}_i-\mathbf a_k\|,
\]
and each sidelink TWR satisfies
\[
\|\mathbf p_i-\mathbf p_j\|
\le
\|\widehat{\mathbf p}_i-\widehat{\mathbf p}_j\|.
\]

Formally, define
\[
\mathbf x_i
=
\mathbf p_i-\widehat{\mathbf p}_i,
\qquad
\mathbf X
=
(\mathbf x_1,\mathbf x_2,\mathbf x_3,\mathbf x_4)
\in\mathbb R^{12}.
\]
Let \(\boldsymbol{\gamma}_e\in\mathbb R^{12}\) denote the joint direction associated with each selected anchor--UE TWR, TWR--broadcast, or sidelink constraint. The non-reduction inequalities imply
\[
\langle\boldsymbol{\gamma}_e,\mathbf X\rangle\le0
\qquad
\text{for every }e.
\]

The verifier collects the four anchor--UE TWR directions, twelve TWR--broadcast directions, and six sidelink directions as
\[
N=
\begin{bmatrix}
\boldsymbol{\gamma}_1 &
\cdots &
\boldsymbol{\gamma}_{22}
\end{bmatrix}
\in\mathbb R^{12\times22}.
\]
It checks that these directions admit strictly positive balancing weights,
\[
\lambda_e>0,
\qquad
\sum_{e=1}^{22}
\lambda_e\boldsymbol{\gamma}_e=\mathbf 0,
\]
and span the full joint displacement space,
\[
\operatorname{rank}(N)=12.
\]

Combining positive balance with the non-reduction inequalities gives
\begin{equation}
\boxed{
0
=
\left\langle
\sum_{e=1}^{22}\lambda_e\boldsymbol{\gamma}_e,\mathbf X
\right\rangle
=
\sum_{e=1}^{22}
\lambda_e
\langle\boldsymbol{\gamma}_e,\mathbf X\rangle .
}
\label{eq:3d-joint-closure}
\end{equation}
Every term in the final sum is non-positive and every \(\lambda_e\) is strictly positive. Hence,
\[
\langle\boldsymbol{\gamma}_e,\mathbf X\rangle=0
\qquad
\text{for every }e.
\]
Since \(\operatorname{rank}(N)=12\), the measurement directions span \(\mathbb R^{12}\), and therefore
\[
\mathbf X=\mathbf 0.
\]
Thus,
\[
\widehat{\mathbf p}_i=\mathbf p_i,
\qquad
i=1,\ldots,4.
\]

The joint closure is also machine-checked in Lean. The positive-balance and full-rank conditions eliminate every nonzero joint displacement. The verifier computes both checks directly from the known anchor positions and measured UE positions, so no additional ranging is required.

\smallskip
\subsubsection{\textbf{Scheme III: Position Verification by Region Containment}} \label{app:region-containment}

For the construction of \autoref{ssec:region-containment}, each selected measurement defines a region containing all positions consistent with its measured bound. For UE~\(i\), its assigned anchor--UE TWR and TWR--broadcast constraints define an anchor-referenced region \(\mathcal E_i\). Sidelink TWR couples the feasible positions of cooperating UEs through the joint feasible set \(\mathcal R_{ij}\).

Under the delay-only model, every selected bound can only remain unchanged or increase. For the assigned anchor--UE TWR,
\[
\|\mathbf p_i-\mathbf a_i\|
\leq
\widehat{\rho}_i,
\]
and for each TWR--broadcast constraint involving another anchor \(\mathbf a_k\),
\[
\|\mathbf p_i-\mathbf a_i\|
+
\|\mathbf p_i-\mathbf a_k\|
\leq
\widehat{\beta}_{i,k}.
\]
Hence, \(\mathbf p_i\in\mathcal E_i\), and similarly \(\mathbf p_j\in\mathcal E_j\). The shared sidelink satisfies
\[
\|\mathbf p_i-\mathbf p_j\|
\leq
\widehat{s}_{ij},
\]
so
\[
(\mathbf p_i,\mathbf p_j)\in\mathcal R_{ij}.
\]

The containment region \(\mathcal C_i\) consists of the positions of UE~\(i\) that appear in some jointly feasible configuration:
\[
\mathcal C_i
=
\left\{
\mathbf q_i:
\exists\,\mathbf q_j,\,
(\mathbf q_i,\mathbf q_j)\in\mathcal R_{ij}
\right\},
\]
with \(\mathcal C_j\) defined analogously. Since \((\mathbf p_i,\mathbf p_j)\in\mathcal R_{ij}\), the true positions satisfy
\[
\mathbf p_i\in\mathcal C_i,
\qquad
\mathbf p_j\in\mathcal C_j.
\]

An adversarial delay may enlarge an anchor--UE TWR, TWR--broadcast, or sidelink bound, but it cannot remove the true position from the corresponding feasible region. Additional measurements can remove false candidate positions, while the true joint configuration continues to satisfy every selected constraint. Thus, the true position remains inside each UE's containment region throughout verification.

In the noiseless model, verification follows when a containment region becomes a singleton. If
\[
\mathcal C_i=\{\widehat{\mathbf p}_i\},
\]
then \(\mathbf p_i\in\mathcal C_i\) implies
\begin{equation}
\boxed{
\mathbf p_i\in\mathcal C_i,
\qquad
\mathcal C_i=\{\widehat{\mathbf p}_i\}
\quad\Longrightarrow\quad
\widehat{\mathbf p}_i=\mathbf p_i .
}
\label{eq:region-singleton-closure}
\end{equation}
The same argument applies to every participating UE. Hence, if every containment region is a singleton, then
\[
\widehat{\mathbf p}_k=\mathbf p_k
\]
for every participating UE~\(k\).

The measurement-selection rule determines how quickly the containment regions shrink, but not the integrity argument. Any selected set of measurements is sufficient once the containment region of every participating UE becomes a singleton. The Lean proof captures the two required properties: delay-only enlargement preserves the true position in the feasible set, and singleton containment identifies the true position as shown in Figure~\ref{lst:region-containment}.

\begin{figure}[t]
\begin{lstlisting}[style=leanone]
-- Scheme III: Position Verification by Region Containment

-- Delay-only enlargement preserves the true position
theorem region_containment
    (g : ι → F → ℝ) (u : F) (r r' : ι → ℝ)
    (htrue : ∀ e, g e u ≤ r e)
    (henlarge : ∀ e, r e ≤ r' e) :
    ∀ e, g e u ≤ r' e

-- Singleton containment identifies the true position
theorem singleton_intersection
    (g : ι → F → ℝ) (u p : F) (r : ι → ℝ)
    (hu : ∀ e, g e u ≤ r e)
    (hsingle : ∀ y, (∀ e, g e y ≤ r e) → y = p) :
    p = u
\end{lstlisting}
\caption{Machine-checked region containment and singleton position verification.}
\label{lst:region-containment}
\end{figure}

\end{document}